\documentclass[a4paper,10pt]{article}

\usepackage{multirow}
\usepackage{jcappub} 
\usepackage{makecell}
\usepackage{orcidlink}
\usepackage{subcaption}
\usepackage{aas_macros}

\definecolor{blue-violet}{rgb}{0.54, 0.17, 0.89}

\title{The Lightest (Cannot Quite) Weigh the Heaviest: Dark Matter Halo Masses from the C$\boldsymbol{\nu}$B}

\author[a,b]{Pietro Ghedini \orcidlink{0009-0001-4861-4867}}
\author[a,c]{, Stefano Gariazzo \orcidlink{0000-0002-4160-6987}}

\affiliation[a]{Instituto de Física Corpuscular (IFIC), CSIC‐UV}
\affiliation[b]{Departament de Física Teòrica, UV, Spain}
\affiliation[c]{University of Turin, Physics department and INFN, Sezione di Torino, Via P. Giuria 1, I–10125 Torino, Italy}

\emailAdd{pietro.ghedini@ific.uv.es}
\emailAdd{gariazzo@ific.uv.es}

\abstract{The gravitational potential of the Milky Way modifies the local distribution of relic neutrinos, making the expected signal from the Cosmic Neutrino Background (C$\nu$B) sensitive to the properties of the galactic dark matter halo. Since such dependence is primarily affected by the mass of the Milky Way, $M_\mathrm{MW}$, we aim to use a direct detection experiment in order to constrain it. Focusing on a PTOLEMY-like experiment, we investigate the sensitivity to the halo mass under different assumptions on the detector energy resolution, target mass and neutrino mass. Although the neutrino clustering exhibits a clear dependence on the Milky Way halo mass, we find that obtaining constraints on it is difficult because an observation of multiple neutrino capture peaks is required in order to break the degeneracies with other parameters. In the most optimistic case identified in our analysis, we find that a bigger and more precise PTOLEMY-like experiment could obtain an indication of a positive neutrino measurement of the Milky Way halo mass, while a claim for a measurement would require an even better experimental setup. Such constraint would be not competitive with existing astrophysical measurements, but since it will be obtained with a totally complementary method, it will confirm our knowledge of the Milky Way halo in an independent way.}

\begin{document}
\maketitle
\flushbottom

\section{Introduction}
\label{sec:intro}

One of the oldest relic backgrounds predicted by the standard cosmological model (called $\Lambda$CDM after the cosmological constant $\Lambda$ and Cold Dark Matter, CDM, the two components contributing most of the universe's energy density today), is the so-called Cosmic Neutrino Background (C$\nu$B), a relic background radiation of neutrinos that decoupled when the universe was about 1 second old, which carries information about the very early Universe. Its cosmological effects have been indirectly observed, for example on the growth of structure~\cite{Follin:2015hya} and on the effective number of relativistic species, $N_\mathrm{eff}$, measured to be consistent with the Standard Model prediction, $N_\mathrm{eff}$ = 3.044~\cite{Akita:2020szl,Bennett:2020zkv,Cielo:2023bqp,Froustey:2020mcq,Escudero:2025kej,Bennett:2019ewm,Drewes:2024wbw,Binder:2024vmy}, by CMB experiments\footnote{Recent precise CMB measurements from the ACT~\cite{AtacamaCosmologyTelescope:2025blo} and the SPT~\cite{SPT-3G:2025bzu} collaborations, when combined with Planck data~\cite{Planck:2018vyg}, give a lower value for $N_\mathrm{eff} = 2.82\pm0.12$~\cite{SPT-3G:2025bzu}, in slight tension with the SM prediction. However, a recent analysis~\cite{Tristram:2025you} has shown that, when including the improved Planck PR4 data release and adopting a coherent treatment of foregrounds, the inferred $N_\mathrm{eff}=3.031\pm0.130\,(\mathrm{stat)\pm0.045\,(\mathrm{fg})}$ is in agreement with the standard model expectation.}. However, a direct detection still remains challenging because of the low energies carried by these relic neutrinos. Several detection methods have been proposed, see~\cite{Bauer:2022lri}. Among them, due to its particular kinematic conditions that do not require an energy threshold for the incoming neutrinos, the most promising one is neutrino capture on $\beta$-unstable nuclei~\cite{Cocco:2007za}, which was adopted to design the PTOLEMY proposal (Princeton, later renamed Pontecorvo, Tritium Observatory for Light, Early-universe, Massive-neutrino Yield)~\cite{Betts:2013uya,PTOLEMY:2018jst,PTOLEMY:2019hkd}, which plans to use Tritium $^3$H as a target for the capture of relic neutrinos.

In a PTOLEMY-like experiment, which cannot gather information about the directionality of the incoming neutrinos, the aim is to be able to measure the interactions of a local density of these relic neutrinos. After decoupling, the relic neutrinos in principle free-stream until today.
In practice, due to the effect of the gravitational potential of local structures, on smaller scales they are expected not to have a homogeneous distribution. The magnitude of the overdensities, which can be observed locally, depends on the neutrino mass and on the properties of the structures through which neutrinos propagate to reach the detector. In this scenario, neutrinos are mostly affected by the gravitational potential of the Milky Way, and in particular by the dark matter halo that surrounds it. This means that the amount of clustering depends on the amount of matter in the galactic halo, i.e.~on $M_\mathrm{MW}$, and on the mass of the lightest neutrino, $m_\mathrm{lightest}$. Different values of the clustering then translate into different signals in the detector, potentially leaving an observable imprint on the neutrino capture rate.

This connection provides an interesting opportunity to develop an additional and complementary probe of the Milky Way dark matter halo mass, $M_\mathrm{MW}$, that is independent of traditional astrophysical measurements. Indeed, the only determinations we have so far are all related to astrophysics and rely on different methods and tracers, leading to an average result of $M_\mathrm{MW}\sim\mathcal{O}(10^{12}M_\odot)$, see Section~\ref{sec:MMW} or Ref.~\cite{Wang:2019ubx} for details.

In this work we explore this possibility. We first compute how the local neutrino clustering depends on $M_\mathrm{MW}$ and then assess, through a Markov Chain Monte Carlo (MCMC) analysis, whether a PTOLEMY-like experiment could place complementary bounds on $M_\mathrm{MW}$. We do a full analysis, including all the $\beta$-spectrum information in the MCMC, and a reduced one, assuming that the $\beta$-information is known, to test which are the optimal conditions to be able to reconstruct $M_\mathrm{MW}$, without spoiling the precision on the determination of other parameters.

The paper is structured as follows. In Section~\ref{sec:MMW} we provide some details on how the mass of the dark matter halo of the Milky Way has been constrained so far, while in Section~\ref{sec:relicnu}, after providing general properties of relic neutrinos, we explain what is the neutrino clustering. Section~\ref{sec:methodology} provides a brief description on how to model the beta decay and the neutrino capture in a PTOLEMY-like experiment, as well as an explanation of the analysis methodology adopted. In Section~\ref{sec:results} we show and discuss our results. Finally, we present our conclusions and final remarks in Section~\ref{sec:conclusions}. 

\section{Measurements of the Milky Way halo mass}
\label{sec:MMW}

The total mass of the Milky Way, and in particular the mass of its dark matter halo, is a key quantity for astrophysics. In addition, it plays a role in probing the $\Lambda$CDM model on small scales (e.g.\ the ``too-big-to-fail'' problem~\cite{BoylanKolchin2011,BoylanKolchin2012}) and fixes the local DM density relevant for direct and indirect detection experiments.

Since dark matter does not emit or absorb electromagnetic radiation, its distribution can only be inferred through its gravitational effects on visible matter, by studying the kinematics of baryonic or radiative tracers. In order to constrain the amount of dark matter present in the halo of our Milky Way, $M_\mathrm{MW}$, a plethora of different (and complementary) techniques has been developed to estimate the galactic halo mass, ranging from dynamical to gravitational observations (see Figure 1 of~\cite{Wang:2019ubx} and~\cite{2023PPulO.228...57B,2023ARep...67..812B} for recent reviews). In the following, we briefly discuss some of the methods used to determine $M_\mathrm{MW}$.

The most direct constraint comes from the galactic rotation curve. Assuming that objects, like stars, follow approximately circular orbits, their velocity is related to the enclosed mass by
\begin{equation}
    v_c^2(R)=\frac{G_NM(R<R')}{R}~,
\end{equation}
where $M(R<R')$ is the mass enclosed in a sphere of radius $R'$ centred in the origin of the galaxy. The first observation of a plateau in the rotation curve at distances larger than the ones in which we can observe ordinary (luminous) matter led to the introduction of the concept of dark matter and it is still used today to place constraints on the mass of dark matter halos of galaxies. Rotation curve measurements, however, only constrain the mass within the region where kinematic tracers are available. Estimating the total halo mass therefore requires extrapolating the mass profile to much larger radii, usually by assuming a specific density profile such as the NFW~\cite{Navarro:1995iw} or the Einasto~\cite{1965TrAlm...5...87E} profiles. The advent of the Gaia collaboration~\cite{Gaia:2016zol,Clementini:2022jum} has enabled precise measurements of $v_c(R)$ out to $R\sim 25$--$30$ kpc using red-giant and classical-Cepheid tracers~\cite{2019ApJ...871..120E}. Extending the rotation curve to $R\gtrsim 30$--$100$~kpc requires halo tracers such as blue horizontal-branch, K-giant stars, globular clusters and satellite dwarf galaxies~\cite{SDSS:2008nmx,2016MNRAS.463.2623H,2020MNRAS.494.4291C}. In~\cite{2020MNRAS.494.4291C}, for example, an estimate\footnote{$M_{200}$ is an alternative way to define the virial mass. It corresponds to the mass enclosed within a radius, $R_{200}$, inside which the mean density is 200 times the critical density of the Universe.} of $M_{200}=(1.12^{+0.20}_{-0.22})\times 10^{12}M_\odot$ is obtained exploiting Gaia DR2 Galactic rotation curves and other data.

A complementary, single-point constraint on $M_\mathrm{MW}$ comes from the local escape speed $v_\mathrm{esc}(R_\odot)$, inferred from the high-velocity tail of the stellar speed distribution in the Solar neighbourhood~\cite{2019MNRAS.485.3514D,2021AA...649A.136K}. Recently, a considerably lower measurement has been reported using this method, $M_{200}=(7.0^{+1.9}_{-1.2})\times10^{11}M_\odot$~\cite{Necib:2021vxr}.

After the precise results of the Gaia collaboration, independent determinations can be obtained from the dynamics of halo stars, globular clusters, dwarf satellite galaxies or tidal stellar streams, with tidal streams from disrupting satellites and globular clusters providing some of the tightest local constraints on the Galactic potential~\cite{2019MNRAS.486.2995M,2021MNRAS.502.4170R,2023MNRAS.524.2124P}. In~\cite{2023MNRAS.524.2124P}, a constraint of $M_{200}=(1.08\pm0.22) \times10^{12}M_\odot$ is reported\footnote{In the original paper~\cite{2023MNRAS.524.2124P} the dark matter halo mass is actually called $M_{200}^h$, while $M_{200}$ takes into account also baryonic information. We choose to use $M_{200}$ to actually report the bound on $M_{200}^h$, for consistency with the previous bounds.}.

Complementary approaches have also been proposed, without directly using the dynamics of luminous tracers, such as those in the growing field of cosmological simulations~\cite{2016MNRAS.457..844F}. Instead of modelling individual dynamical tracers, the latter approach compares the observed properties of the Milky Way with galaxies formed in large cosmological simulations. The inferred halo masses naturally depend on the adopted cosmological model and on the treatment of baryonic physics, but they provide a useful cross-check of purely dynamical estimates. An entirely independent constraint on the combined MW+M31\footnote{M31 refers to the Andromeda galaxy.} (and hence, statistically, the MW) mass comes from the timing argument~\cite{1959ApJ...130..705K}, treating the MW and M31 as an isolated two-body system that expanded away under the Hubble flow before turning around and falling back together under their mutual gravity~\cite{Gonzalez:2013pqa,2014MNRAS.443.2204P,Sawala:2023sec}. In~\cite{{Benisty:2024lsz}} two different constraints are derived for the joint mass, with or without the inclusion of the effect of the Large Magellanic Cloud (LMC), $M_{MW+M31}=(2.33\pm0.72)\times10^{12}M_\odot$ and $M_{MW+M31}=(3.89\pm0.62)\times10^{12}M_\odot$ respectively.

In the context of cosmology, the Dark Energy Spectroscopic Instrument (DESI) recently reported its own determination of the mass of the Milky Way~\cite{DESI:2026cpp}. As a matter of fact, in addition to the cosmological goals, the DESI collaboration also has a Milky Way Survey (DESI MWS)~\cite{Cooper:2022sdk} and a Milky Way Backup Program (DESI MWBP)~\cite{2026AJ....171..348D}, which have collected one of the largest spectroscopic surveys of faint stars in the Milky Way. By combining all methods and tracers considered in their work, they report a measurement of $M_{200}=(1.19^{+0.14}_{-0.12})\times10^{12}M_\odot$\footnote{In the original paper, $M_{200c}$ is used to report the virial mass constraint. For consistency with the rest of the text, we choose to use $M_{200}$.} (see Figure 14 of~\cite{DESI:2026cpp} for a comparison with previous estimates and for a summary of all the methods and tracers considered by the DESI collaboration).

Current estimates of the Milky Way halo mass generally converge on a value of order $M_\mathrm{MW}\sim\mathcal{O}(10^{12}M_\odot)$~\cite{2016ARAA..54..529B}, depending on the adopted analysis methodology (see Figure 1 of~\cite{Wang:2019ubx}), with an uncertainty of at least a factor of two across different methods. One should bear in mind that each observational probe samples different regions of the Galactic potential and is affected by distinct systematic uncertainties. Consequently, independent approaches capable of constraining the Galactic halo mass through different physical observables remain highly valuable, both as consistency checks and as means of reducing systematic uncertainties.

\section{Relic neutrinos}
\label{sec:relicnu}

\subsection{Neutrino decoupling in the early universe}
\label{sec:decoupling}

In the early Universe neutrinos remain in equilibrium with the thermal bath through weak interactions
\begin{equation}
    \nu e^\pm\leftrightarrow\nu e^\pm~; \qquad
    \nu\nu\leftrightarrow\nu\nu~; \qquad
    \nu\bar\nu\leftrightarrow\nu\bar\nu~; \qquad
     e^+e^-\leftrightarrow\nu\bar{\nu}~. 
\label{eq:weakprocesses}
\end{equation}
As the Universe expands and cools down, the rate of the weak processes, $\Gamma_\nu \sim G_F^2 T^5$, decreases until it becomes smaller than the Hubble expansion rate, which evolves as $H\sim \sqrt{G_N}T^2$, where $T$ is the temperature of the primordial plasma. After neutrino decoupling, which occurs at a temperature of order $T_\mathrm{dec}\sim1\,\mathrm{MeV}$~\cite{Dolgov:2002wy}, photons get reheated relative to the neutrinos, due to the fact that $e^+e^-$ annihilations are still happening. The photon temperature increases with respect to the decoupled neutrino one by a factor which is, for instantaneous decoupling,

\begin{equation}
    T_\gamma=\left(\frac{11}{4}\right)^{1/3}T_\nu~.
\end{equation}

Using the knowledge of the present CMB temperature, $T_{\gamma,0}=0.235$ meV (2.725 K)~\cite{Fixsen:2009ug}, we can derive the expected temperature of neutrinos today, $T_{\nu,0}\simeq0.168$ meV (1.945 K). After decoupling, neutrinos free-stream and, to first approximation, we can assume that their distribution function is given by a Fermi-Dirac distribution, unless they undergo significant interactions or clustering.

However, neutrino decoupling is not instantaneous: the energy dependence of the weak interactions in Equation (\ref{eq:weakprocesses}) and the fact that it happens around the same time as $e^+e^-$ annihilations lead to small distortions to the Fermi-Dirac distribution, with a residual entropy transfer in the neutrino sector. These non-equilibrium effects are encoded in the effective number of neutrino species, $N_\mathrm{eff}$. Naively, one would expect $N_\mathrm{eff}=3$, as would be obtained considering the instantaneous decoupling limit, but once flavour oscillations and finite-temperature quantum electrodynamics (QED) corrections to the electromagnetic plasma are properly included, one obtains a slightly higher value, with state-of-the-art computations converging on $N_\mathrm{eff}=3.044$~\cite{Akita:2020szl,Bennett:2020zkv,Cielo:2023bqp,Froustey:2020mcq,Escudero:2025kej,Bennett:2019ewm,Drewes:2024wbw,Binder:2024vmy}.

The relic neutrinos produced around decoupling constitute the so-called Cosmic Neutrino Background (CNB or C$\nu$B), the neutrino analogue of the Cosmic Microwave Background (CMB). Due to the temperature difference with photons and the fact that neutrinos only interact weakly and not electromagnetically, relic neutrinos have energies that make them hard to detect. For this reason, the C$\nu$B has not yet been directly detected, but its gravitational imprint is well established, since the free-streaming of relativistic neutrinos suppresses the growth of small-scale matter perturbations and produces a characteristic phase shift in the baryon acoustic oscillation pattern imprinted on the CMB~\cite{Follin:2015hya}. 

Until now, several methods have been proposed to directly detect the C$\nu$B, as detailed for example in \cite{Bauer:2022lri}, but most of them fail to match the required sensitivity by several orders of magnitude, given the currently available technologies and the difficulty of detecting neutrinos with such low energies, $E_\nu \sim \mathcal{O}(10^{-4})$ eV. The only method that may have a more timely application, neutrino capture on $\beta$-decaying nuclei~\cite{Cocco:2007za}, relies on the fact that relic neutrinos can trigger a reaction (for example $n+\nu_e\rightarrow p+e^-$) similar to $\beta$-decay ($n\rightarrow p+e^-+\bar\nu_e$), but with a final-state electron energy above the $\beta$-decay endpoint.
The difference between the electron energy and the $\beta$-decay endpoint is the neutrino energy, equal to its mass for non-relativistic neutrinos.
If detected, such an electron would be the smoking gun of a process that involves electron neutrinos with extremely low energies. Since the number density of the C$\nu$B is much higher than that of low-energy neutrinos from any other source, this would correspond to a direct detection of relic neutrinos. Based on the kinematics of the process, the optimal element to build an experiment based on such reaction is Tritium ($^3$H)~\cite{Cocco:2007za}, according to the process $^3$H$+\nu_e\rightarrow^3$He$^++e^-$, on which the PTOLEMY experiment~\cite{Betts:2013uya,PTOLEMY:2018jst,PTOLEMY:2019hkd} is built. Beyond its primary goal of detecting the C$\nu$B, PTOLEMY will also be sensitive to the absolute neutrino mass scale and mass ordering through the shape of the $\beta$-decay spectrum near its endpoint.

\subsection{Neutrino clustering}
\label{sec:clustering}

Neutrino clustering is defined, for each mass eigenstate $i$, as
\begin{equation}
    f_{\nu,\,i} = \frac{n_{\nu,\,i}}{n_0}~,
    \label{eq:clustering}
\end{equation}
where $n_0=56\,\mathrm{cm}^{-3}$ is the cosmological average number density, per family and per degree of freedom, while $n_{\nu,\,i}$ is the local number density. This can be obtained by solving the equations of motion of individual neutrinos, following the so-called N-one-body method~\cite{Ringwald:2004np}, which consists in evolving the motion of single neutrinos within the evolving gravitational potential of the local environment. Such a method is applicable because relic neutrinos have a negligible gravitational influence on the galaxy, given the diffuseness of the C$\nu$B, a characteristic that allows us to evolve each neutrino independently, as a test particle, rather than being tracked as part of a full N-body system. Technically, the evolution is made backwards (i.e.\ starting today and going back in time to reconstruct where the neutrinos reaching Earth today came from), and then applying the Liouville theorem in order to compute the appropriate neutrino distribution~\cite{Mertsch:2019qjv}.

The neutrino equations of motion can be derived from the following Hamiltonian\footnote{Note that we can make use of Newton's theory because it is sufficiently accurate to capture the motion of at least two of the heavier states at recent times and on galaxy scales.}, in an evolving matter background

\begin{equation}
    \mathcal{H}=\frac{1}{2am_\nu}\left(p_x^2+p_y^2+p_z^2\right) + am_\nu\Phi(\vec{x},t)~.
    \label{eq:hamiltonian}
\end{equation}

In order to solve the equations of motion, we need an expression for the gravitational potential $\Phi$, which in our case receives only the contribution of the dark matter halo in the Milky Way. As shown in~\cite{Mertsch:2019qjv}, the baryonic components contribute to the neutrino clustering signal sub-dominantly compared to the dark matter halo. Given the qualitative scope of this work, we can safely neglect these contributions to the gravitational potential. Assuming a Navarro-Frenk-White profile~\cite{Navarro:1995iw} for the density profile of the dark matter in our galaxy,
\begin{equation}
    \rho_\mathrm{NFW}(r)=\frac{\rho_0}{\frac{r}{R_s}\left(1+\frac{r}{R_s}\right)^2}~,
    \label{eq:NFW}
\end{equation}
and using the Poisson equation, $\nabla^2\Phi(\vec{x},t)=4\pi Ga^2\rho$, we can compute the gravitational potential $\Phi$, obtaining
\begin{equation}
    \Phi_\mathrm{NFW}(r)=-4\pi G\rho_0R_s^3\left[\frac{\ln\left(1+\frac{m}{R_s}\right)}{r}-\frac{R_\mathrm{vir}}{M(R_s+R_\mathrm{vir})}\right]~,
    \label{eq:NFWPhi}
\end{equation}
where $m=\min(r,R_\mathrm{vir})$, $M=\max(r,R_\mathrm{vir})$, $R_\mathrm{vir}$ is the virial radius, related to the scale radius $R_s$ via the concentration parameter $R_s c=R_\mathrm{vir}$, and, finally, $\rho_0$ is the normalization. 

\begin{figure}[t!]
    \centering
    \includegraphics[width=\linewidth]{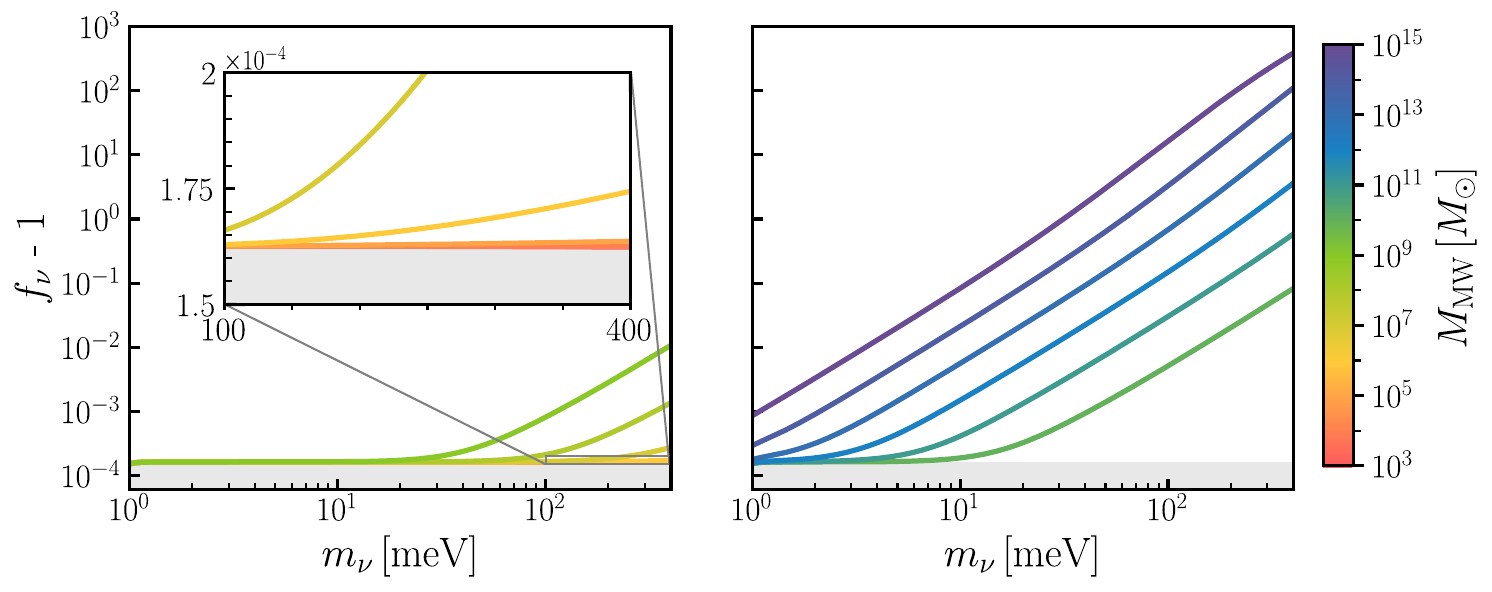}
    \caption{Plot showing how the neutrino clustering is affected by changing the Milky Way's dark matter halo mass. \emph{Left panel}: we show the clustering for masses in the range $M_\mathrm{MW}\in[10^3,10^9]M_\odot$, highlighting the region in which we can notice the small differences due to small values of $M_\mathrm{MW}$. \emph{Right panel}: we consider $M_\mathrm{MW}\in[10^{10},10^{15}]M_\odot$. We show in gray the region where our numerical settings prevent to obtain the correct value of $f_\nu-1$.}
    \label{fig:clusteringMMW}
\end{figure}

If we change the mass of the dark matter halo, $M_\mathrm{MW}$, this implies that we will have a change in the gravitational force that neutrinos feel while travelling, consequently modifying their clustering, as shown by the different color lines in Figure~\ref{fig:clusteringMMW}. To properly take into account the effect of different masses, we rescale the parameters entering the gravitational potential $\Phi$, assuming as standard the values\footnote{These values are obtained at redshift $z=0$ and correspond to a dark matter halo mass of $M_\mathrm{MW}=2.03\times10^{12} M_\odot$.} reported in Table 1 of~\cite{Mertsch:2019qjv}, e.g.\ $R_\mathrm{vir}=333.5$ kpc, $R_s=19.9$ kpc and $\rho_0=1.06\times10^7\,M_\odot\mathrm{kpc}^{-3}$.
The observed plateau for small halo masses at around $f_\nu-1\sim10^{-4}$ is a purely numerical artifact.
In principle, one would expect that $f_\nu-1\rightarrow0$ when both $M_\mathrm{MW}\rightarrow0$ and $m_\nu\rightarrow0$.
The plateau is a result of finite numerical precision when reconstructing the neutrino distribution today and depends on the momentum grid used to solve the equations of motion. Indeed, by playing with the momentum grid, one can change the position of the plateau, confirming its numerical origin.
Although a finer grid that extends to higher momenta could further lower the plateau, this would lead to a higher computational time. However, for the purposes of our study, an uncertainty at the level of $10^{-4}$ on the lower values of $f_{c}$ is perfectly acceptable and we decided not to go further in improving the numerical precision at the expense of longer calculations.

The dependence of the neutrino clustering factor on the MW halo shown in Figure~\ref{fig:clusteringMMW}, allows us to learn about the halo mass given the number of events observed by an experiment like PTOLEMY, as explained in the next section. In particular, the neutrino capture rate in a non-directional experiment depends on the neutrino clustering at the Earth's position ($\vec{x}_\oplus$) and today ($z=0$), when the neutrino distribution is no longer a Fermi-Dirac distribution, $f^\mathrm{FD}$, meaning that we do not know how to easily compute the neutrino number density today,
\begin{equation}
    n_\nu(z=0)=g_\nu\int\frac{d^3p}{(2\pi)^3}f_0~,
\end{equation}
needed to compute the clustering (see Equation~\ref{eq:clustering}) \footnote{
Since the angular dependence is integrated out, we do not discuss here the differences in the flux of relic neutrinos coming from the different directions. Their existence, however, may allow a better determination of the MW mass, to be investigated in a future study.}.
Luckily, we can make use of Liouville's theorem~\cite{2002clme.book.....G} to map the phase distribution to the Fermi-Dirac one, valid in the homogeneous Universe before halo formation. Indeed, this theorem tells us that the phase-space distribution must be conserved along each neutrino trajectory, meaning that after evolving from $z=0$ to a certain $z_\mathrm{back}$, we can compute the neutrino density today assuming that
\begin{equation}
    f_0(\vec{x}_\oplus,\vec{p}(0),z=0)=f^\mathrm{FD}_\mathrm{back}(\vec{x}(z_\mathrm{back}),\vec{p}(z_\mathrm{back}),z_\mathrm{back})\,.
    \label{eq:fmapping}
\end{equation}

A final note on Figure~\ref{fig:clusteringMMW}: the clustering factor depends both on $m_\nu$ and $M_{\rm MW}$, so it is crucial to have a proper determination of the neutrino mass before attempting to constrain the Milky Way one. Luckily, a PTOLEMY-like experiment can determine the neutrino mass from the observation of the $\beta$-decay spectrum alone. Another degeneracy appears when computing the event rate, which is proportional to $n_0 f_{\nu,i}$, where the latter depends on $M_{\rm MW}$. If one can observe only one neutrino capture peak, it is impossible to break the degeneracy and constrain both parameters. The observation of multiple peaks at different neutrino masses, however, allows this possibility, as we will discuss later.

\section{Methodology}
\label{sec:methodology}

To compute the neutrino clustering\footnote{We always assume a fiducial cosmology, fixing $\Omega_m=0.3111$ and $H_0=67.66$~km/s/Mpc to their respective Planck (TT,TE,EE+lowE+lensing+BAO) best fits~\cite{Planck:2018vyg}.} at different masses of the Milky Way's DM halo (as shown in Figure~\ref{fig:clusteringMMW}), we make use of a modified version of the publicly available code \texttt{Cheetah}~\cite{Worku:2024kwv}. This code adopts the N-one-body formalism, briefly described in the previous section, and tracks the neutrino trajectories backwards, starting from today at the Earth's position, and evolving them back in time, until a redshift of choice. For the purpose of this work, we choose to evolve up to $z=4$, value at which we assume that the neutrino distribution was still homogeneous and isotropic (see~\cite{{Mertsch:2019qjv}}).

We then assume that the considered PTOLEMY-like experiment will have a given energy resolution $\Delta$ and it will convert relic neutrinos to electron events, which will be binned depending on the electron energy.
Based on this, we build our own likelihood, inspired by the one\footnote{\protect\url{https://github.com/james-alvey-42/DistNuAndPtolemy}} used in~\cite{Alvey:2021xmq}, following the treatment proposed by the PTOLEMY collaboration in~\cite{PTOLEMY:2019hkd}. Specifically, we consider a binned Poisson\footnote{We use a Poisson likelihood instead of a Gaussian one because most of the expected sensitivity on the C$\nu$B detection comes from bins with a small number of events.} likelihood of the form
\begin{equation}
    \ln\mathcal{L}(\boldsymbol{\theta}) = \sum_i\left\{N^i_\mathrm{exp}(\boldsymbol{\hat{\theta}})\ln N^i_\mathrm{th}(\boldsymbol{\theta})-N^i_\mathrm{th}(\boldsymbol{\theta})-\ln\Gamma[N^i_\mathrm{exp}(\boldsymbol{\hat{\theta}})+1]\right\}~,
    \label{eq:loglike}
\end{equation}
where $\boldsymbol{\theta}$ and $\boldsymbol{\hat{\theta}}$ represent respectively the set of parameters of our theory and their corresponding fiducial values (as reported in Tables~\ref{tab:priorscomplete} and~\ref{tab:priorssimplified}). The index $i$ labels the energy bin within the fixed observed energy range. Since the number of bins depends on the experimental energy resolution $\Delta$, in our analyses it is determined from the considered value of $\Delta$. 

Following~\cite{PTOLEMY:2019hkd}, we define the theoretical number of events in the $i$-th bin as
\begin{equation}
N_\mathrm{th}^i(\boldsymbol{\theta})=N_b+A_\beta N^i_\beta+N^i_{\mathrm{C}\nu\mathrm{B}}~,
\end{equation}
where the number of $\beta$ decay (neutrino capture) events in the $i$-th bin is defined as
\begin{equation}
    N_{\beta(\mathrm{C}\nu\mathrm{B})}^i = T\int_{E_i-\Delta/2}^{E_i+\Delta/2}\frac{d\tilde{\Gamma}_{\beta(\mathrm{C}\nu\mathrm{B})}}{dE_e}dE_e.
\end{equation}

\begin{figure}[!htbp]
    \centering
    \includegraphics[width=\linewidth]{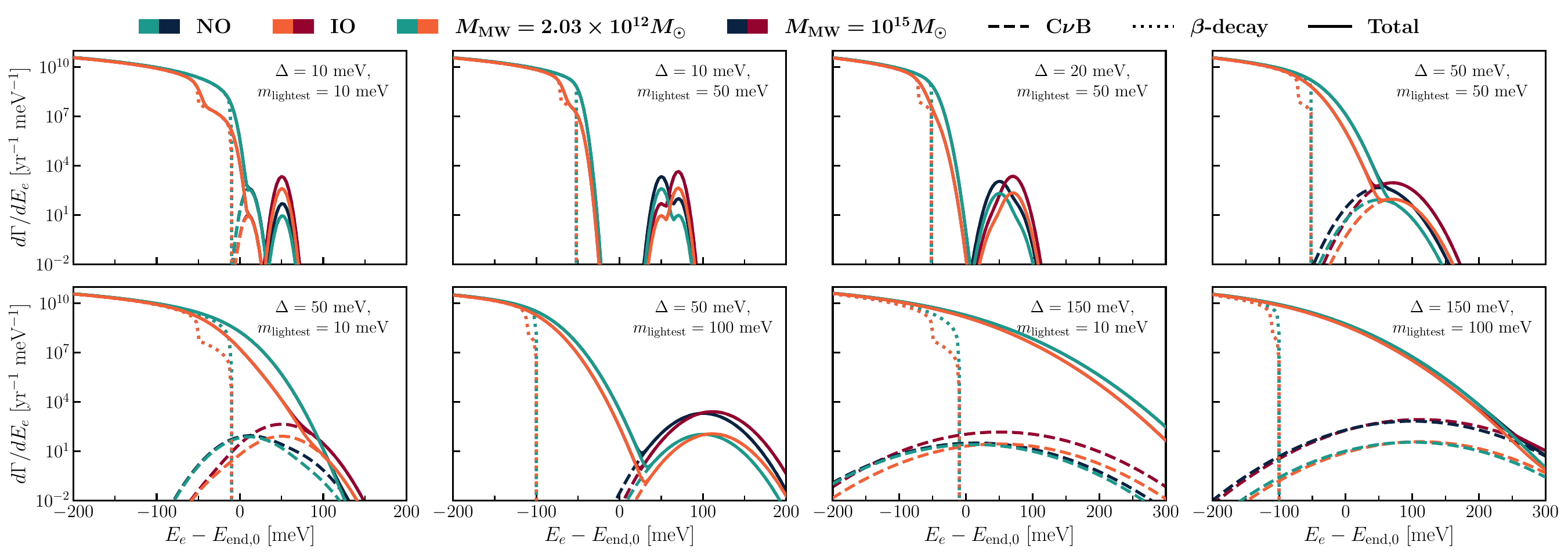}
    \caption{Differential rate for different combinations of the energy resolution of the experiment, $\Delta$, and the lightest neutrino mass state, $m_\mathrm{lightest}$. We show the results assuming both normal (NO) and inverted (IO) mass ordering. Additionally, we split the $\beta$-decay (dotted lines) and the C$\nu$B (dashed lines) contributions, to highlight what is dominating at each energy. We also present the impact of adopting an unrealistic high value of $M_\mathrm{MW}$ on the spectrum. Figure adapted from~\cite{PTOLEMY:2019hkd}.}
    \label{fig:rate}
\end{figure}

In this formula, $T$ is the exposure time and the smeared\footnote{Since we work at a certain (finite) energy resolution $\Delta$, we need to take into account the smearing in the electron spectrum.} rates are defined as 
\begin{equation}
    \frac{d\tilde{\Gamma}_\beta}{dE_e}(E_e) = \frac{1}{\sqrt{2\pi}(\Delta/\sqrt{8\ln2})}\int_{-\infty}^{+\infty}dE'\frac{d\Gamma_\beta}{dE_e}(E')e^{-\frac{(E_e-E')^2}{2(\Delta/\sqrt{8\ln2})^2}}~,
\end{equation}
where $d\Gamma_\beta/dE_e$ is the $\beta$ decay spectrum, and
\begin{equation}
    \frac{d\tilde{\Gamma}_{\mathrm{C}\nu\mathrm{B}}}{dE_e}(E_e) = \frac{1}{\sqrt{2\pi}(\Delta/\sqrt{8\ln2})}\sum_{i=1}^{N_\nu}\Gamma^i_{\mathrm{C}\nu\mathrm{B}} e^{-\frac{(E_e-E_\mathrm{end} - m_i -m_\mathrm{lightest})^2}{2(\Delta/\sqrt{8\ln2})^2}}~,
\end{equation}
where we define
\begin{equation}
\Gamma^i_{\mathrm{C}\nu\mathrm{B}}=N_T|U_{ei}|^2\bar{\sigma}v_\nu f_{\nu,\,i} n_0\,,
\label{eq:gamma_cnb}
\end{equation}
the neutrino capture rate by Tritium nuclei, and the sum is performed over the number of neutrino states.
The neutrino capture and $\beta$-decay spectra are shown in Figure~\ref{fig:rate} for different combinations of both $\Delta$ and $m_\mathrm{lightest}$, assuming both normal and inverted ordering. The key quantity for us is the neutrino clustering $f_{\nu,\,i}$ entering the calculation of the neutrino capture rate in Eq.~\ref{eq:gamma_cnb}, which is the quantity directly affected by different values of $M_\mathrm{MW}$, as explained in Section~\ref{sec:clustering} (see Figure~\ref{fig:clusteringMMW}). To properly take into account this effect in our likelihood, we build an interpolator, based on the output of \texttt{Cheetah}, returning the value of $f_{\nu,\,i}$ for each combination of sampled values of ($m_\mathrm{lightest}$, $M_\mathrm{MW}$).

Given a particular fiducial model, the total number of events that will be measured in the $i$-th bin is given by $N^i_\mathrm{fid}=N^i_\beta(\boldsymbol{\hat{\theta}})+N^i_{\mathrm{C}\nu\mathrm{B}}(\boldsymbol{\hat{\theta}})+N_b$, where $N_b=\Gamma_bT$ is the number of background events given the specific value (reported in Table~\ref{tab:priorscomplete}) assumed by both the (constant) background rate, $\Gamma_b$, and the exposure time, $T$. We then estimate the experimental measurement in the $i$-th bin, entering Equation~\ref{eq:loglike}, to be given by $N_\mathrm{exp}^i(\boldsymbol{\hat{\theta}})=N_\mathrm{fid}^i\pm\sqrt{N_\mathrm{fid}^i}$. This specific dataset is known as the Asimov dataset~\cite{Cowan:2010js} and is obtained assuming no statistical fluctuations around the number of events computed using the fiducial values. For more details on the definition of the beta decay and neutrino capture formalism, as well as the data analysis, we refer to Sections 3 and 4 of~\cite{PTOLEMY:2019hkd}.

To perform the different MCMC analyses, we make use of \texttt{Cobaya}~\cite{Torrado:2020dgo,2019ascl.soft10019T}, while to present the results we make use of \texttt{GetDist} package~\cite{Lewis:2019xzd}. To obtain the bounds presented in the Tables, we make use of a not yet public version of \texttt{unchained}\footnote{\protect\url{https://github.com/nicolabarbieri/unchained_public}.}. We consider two different scenarios (in both we impose the normal ordering, based on the results presented in~\cite{Beccaria:2026uzw,Esteban:2026few}, and we always assume neutrinos to be Dirac particles): 

\textbf{\emph{Complete scenario}$\,-\,$} This represents the standard framework: all parameters relevant to the signal and background model are sampled. We assume an observed energy range $E\in[E_0-2,E_0+3]$ eV, where $E_0$ is the $\beta$ decay endpoint. The list of sampled parameters and the corresponding priors can be found in Table~\ref{tab:priorscomplete}. We also report the fiducial and constant values considered in the analyses.

\begin{table}[!htbp]
\centering\footnotesize\setlength{\tabcolsep}{6pt}
\renewcommand{\arraystretch}{1.35}
\begin{minipage}[t]{0.45\textwidth}
\centering
\begin{tabular}{cc}
\textbf{Sampled parameters} & \textbf{Priors} \\
\hline
{\boldmath$\mathrm{A}_\beta$} & $\mathcal{U}[0,2]$\\
{\boldmath$\ln(N_b)$} & $\mathcal{U}[-1,3]$ \\
{\boldmath$\Delta E_\mathrm{end} \, [\mathrm{meV}]$} & $\mathcal{U}[-1000, 1000]$ \\
{\boldmath$m_\mathrm{lightest} \, [\mathrm{meV}]$} & $\mathcal{U}[1,400]$ \\
{\boldmath$n_0 \, [\mathrm{cm}^{-3}]$} & $\mathcal{U}[0,100]$ \\
{\boldmath$\mathrm{M}_\mathrm{MW} \, [M_\odot]$} & $\mathcal{U}[10^3, 10^{15}]$ \\
\hline
\end{tabular}
\end{minipage}
\hspace{0.02\textwidth}
\begin{minipage}[t]{0.45\textwidth}
\centering
\begin{tabular}{cc}
\textbf{Constants} & \textbf{Values} \\
\hline
{\boldmath$\Gamma_b \, [\mathrm{Hz}]$} & $10^{-5}$ \\
{\boldmath$T \, [\mathrm{years}]$} & 1 \\
{\boldmath$m_\mathrm{Tr}\, [\mathrm{g}]$} & $10^3,10^4$ \\
{\boldmath$\Delta \, [\mathrm{meV}]$} & 1, 3, 10 \\
\hline
\textbf{Fiducial parameters} & \textbf{Values} \\
\hline
{\boldmath$\Delta E^\mathrm{fid}_\mathrm{end} \, [\mathrm{meV}]$} & 0 \\
{\boldmath$m^\mathrm{fid}_\mathrm{lightest} \, [\mathrm{meV}]$} & 1, 2, 5, 10, 20 \\
{\boldmath$n_0^\mathrm{fid} \, [\mathrm{cm}^{-3}]$} & 56 \\
{\boldmath$M_\mathrm{MW}^\mathrm{fid}\, [M_\odot]$} & $2.03\times10^{12}$ \\
\hline
\end{tabular}
\end{minipage}
\vspace{0.5em}
\caption{\emph{Left}: uniform priors on the parameters sampled in the complete scenario analyses. Note that while we sample on $A_\beta$, we will actually show $A_\beta -1$ in the plots and tables, due to numerical precision. In the plots, moreover, we will not show the posteriors on $m_\mathrm{lightest}$, while in both plots and tables we will not show the results on $\ln(N_b)$. \emph{Right}: values of the parameters that we assume to be constant in all analyses, plus the values of the fiducial parameters considered in the different scenarios. Note that the case of $m_\mathrm{lightest}=2$ meV is considered only when the energy resolution of the detector is assumed to be $\Delta=1$ meV.}
\label{tab:priorscomplete}
\end{table}

\textbf{\emph{Simplified scenario}$\,-\,$} In this scenario, instead, we assume that the $\beta$-decay background may be fully resolved by the experiment, so that only the neutrino capture events can be considered for the analysis. Under such assumption, we investigate the conditions that would allow us to place a constraint on the mass of the DM halo of the Milky Way, $M_\mathrm{MW}$. Given that the $\beta$ spectrum dominates at most energies and leads to degeneracies between the parameters considered in the complete scenario, we assume that the $\beta$ spectrum will be very well known at the time of the fit and consequently we fix the related  parameters (i.e.\ $A_\beta$, $\Delta E_\mathrm{end}$ and $m_\mathrm{lightest}$) to their corresponding fiducial values\footnote{Note that the capacity to reconstruct the mass of the lightest neutrino state mostly comes from the slope of the $\beta$ spectrum, so in this second scenario we will assume $m_\mathrm{lightest}$ to take its corresponding fiducial value and we do not sample over it. We actually validated that the impact on the error of the determination of the remaining parameters is negligible.}. Consequently, by doing so, we are able to remove some of the degeneracies and better determine the less known part of the spectrum and the related parameters, the ones corresponding to neutrino capture, which are also the most interesting ones for the purpose of this work. In the analyses, we will sample over a reduced set of parameters \{$\ln(N_b)$, $M_\mathrm{MW}$, $n_0$\} and, additionally, we choose to reduce the observed energy range $E\in[E_0-0.1,E_0+0.5]$ eV, with respect to the complete scenario. As shown in Table~\ref{tab:priorssimplified}, we consider also, in some analyses, a reduced prior for $M_\mathrm{MW}$, in order to test the prior dependence of the constraints. Lastly, we push to over-optimistic (by improving up to a factor $10^3$ with respect to the initial PTOLEMY specifications~\cite{PTOLEMY:2018jst}) values the amount of Tritium in the detector, $m_\mathrm{Tr}$, exposure time, $T$, and energy resolution, $\Delta$.
As we will see, such extreme values are required in order to achieve some significant constraints on $M_\mathrm{MW}$, which are practically impossible to be obtained with the PTOLEMY configuration.

\begin{table}[!htbp]
\centering\footnotesize\setlength{\tabcolsep}{6pt}
\renewcommand{\arraystretch}{1.8}
\begin{tabular}{cc}
\textbf{Sampled parameters} & \textbf{Priors} \\
\hline
{\boldmath$\mathrm{M}_\mathrm{MW} \, [M_\odot]$} & \makecell{$\mathcal{U}[10^3, 10^{15}]$\\$\mathcal{U}[10^3, 10^{14}]$} \\
\hline\hline
\textbf{Constants} & \textbf{Values} \\
\hline
{\boldmath$T \, [\mathrm{years}]$} & 1, 5, 10 \\
{\boldmath$m_\mathrm{Tr}\, [\mathrm{g}]$} & $10^3,10^4,10^5$ \\
{\boldmath$m_\mathrm{lightest} \, [\mathrm{meV}]$} & \makecell{1, 10, 20, 30, 40, 50,\\60, 70, 80, 90, 100} \\
\hline
\end{tabular}
\vspace{0.5em}
\caption{Table summarising the changes in the sampled and fiducial parameters, as well as for the constants, with respect to the complete scenario. The parameters not reported here have the same priors or values as in Table~\ref{tab:priorscomplete}. Note that now $m_\mathrm{lightest}$ is not considered as fiducial, since we do not sample over it.}
\label{tab:priorssimplified}
\end{table}

\section{Results}
\label{sec:results}

In this section we present the results of our MCMC analyses in the two distinct scenarios considered here. In the tables we present the 95\% C.L.\ bounds on the whole set of parameters (see Tables~\ref{tab:priorscomplete} and~\ref{tab:priorssimplified}), except $\ln(N_b)$, while in the corner plots, where both 68\% and 95\% C.L.\ contours are shown, we also avoid showing $m_\mathrm{lightest}$ when sampled. When we have a best fit different from zero at 68\% C.L.\ for $M_\mathrm{MW}$, it is explicitly indicated in the tables. In both tables and plots for the complete scenario, we substitute $A_\beta$ with $A_\beta -1$. 

\subsection{Complete scenario}

\begin{figure}[t]
    \centering
    \includegraphics[width=0.495\linewidth]{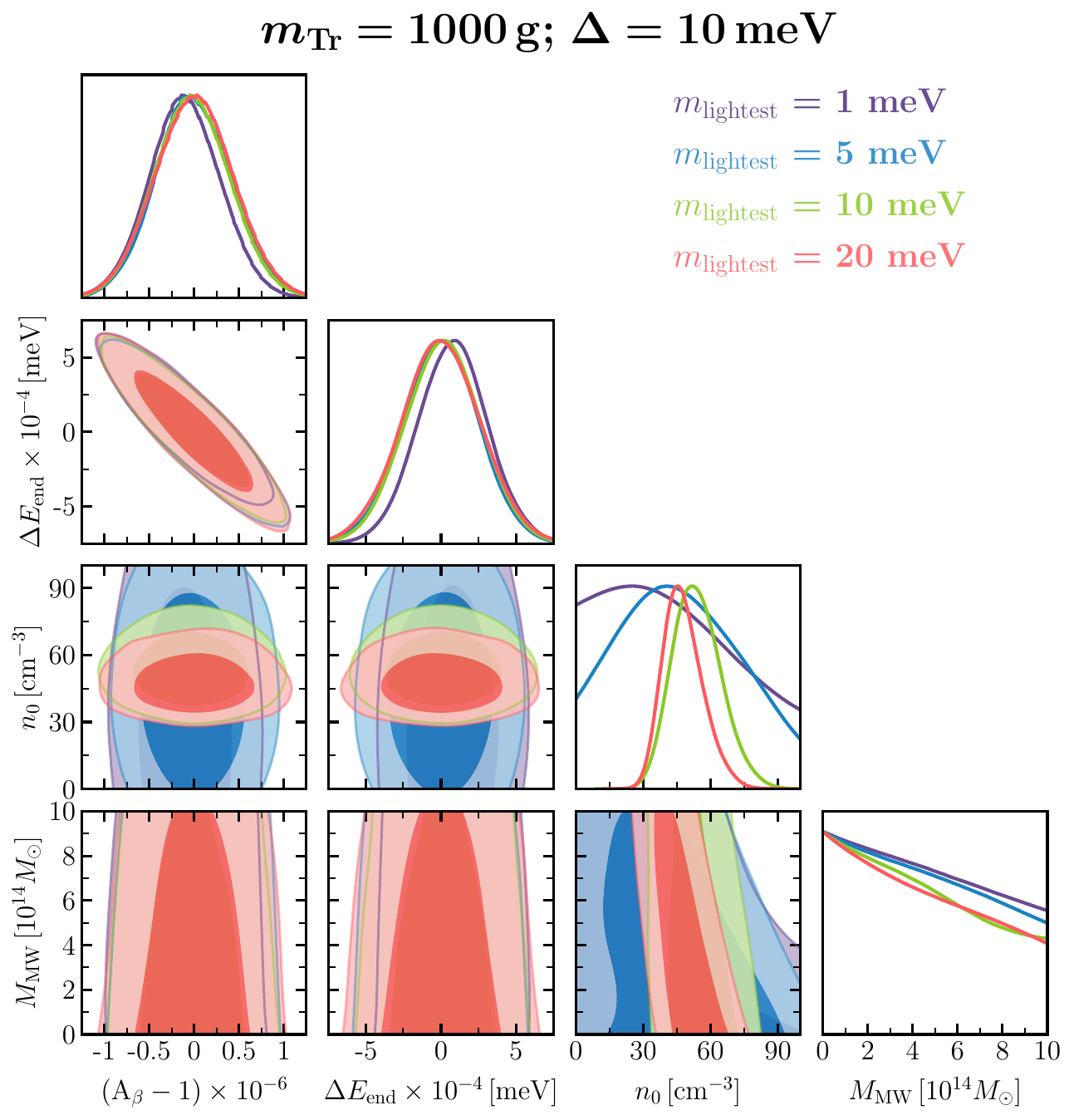}
    \includegraphics[width=0.495\linewidth]{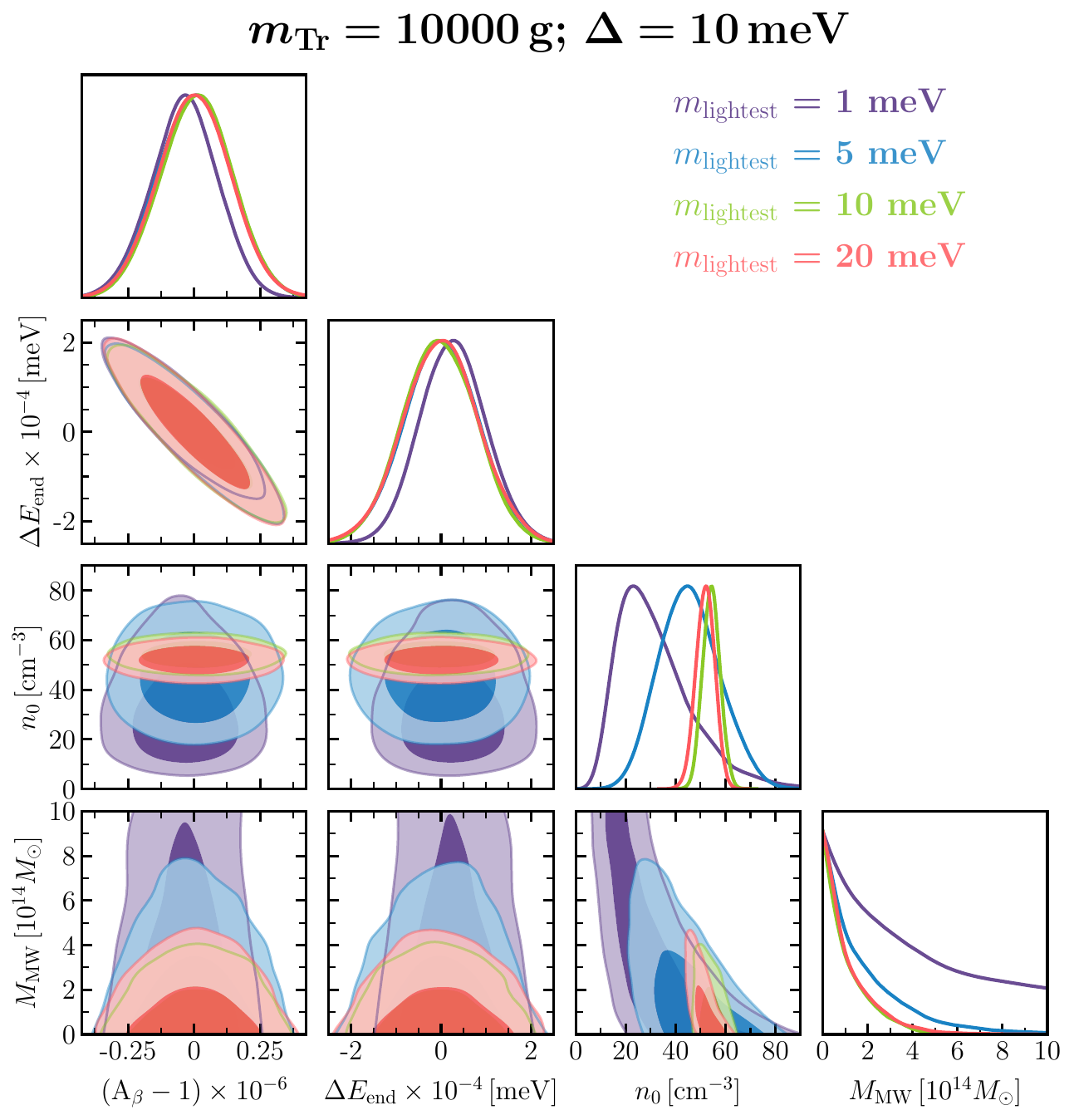}
    \caption{Corner plot showing the 68\% and 95\% C.L. bounds on the parameters in the case in which the target mass is assumed to be $m_\mathrm{Tr}=1000$ g (\textit{left}) and $m_\mathrm{Tr}=10000$ g (\textit{right}), while the experimental energy resolution is $\Delta=10$ meV.}
    \label{fig:delta10}
\end{figure}

\begin{figure}[t]
    \centering
    \includegraphics[width=0.495\linewidth]{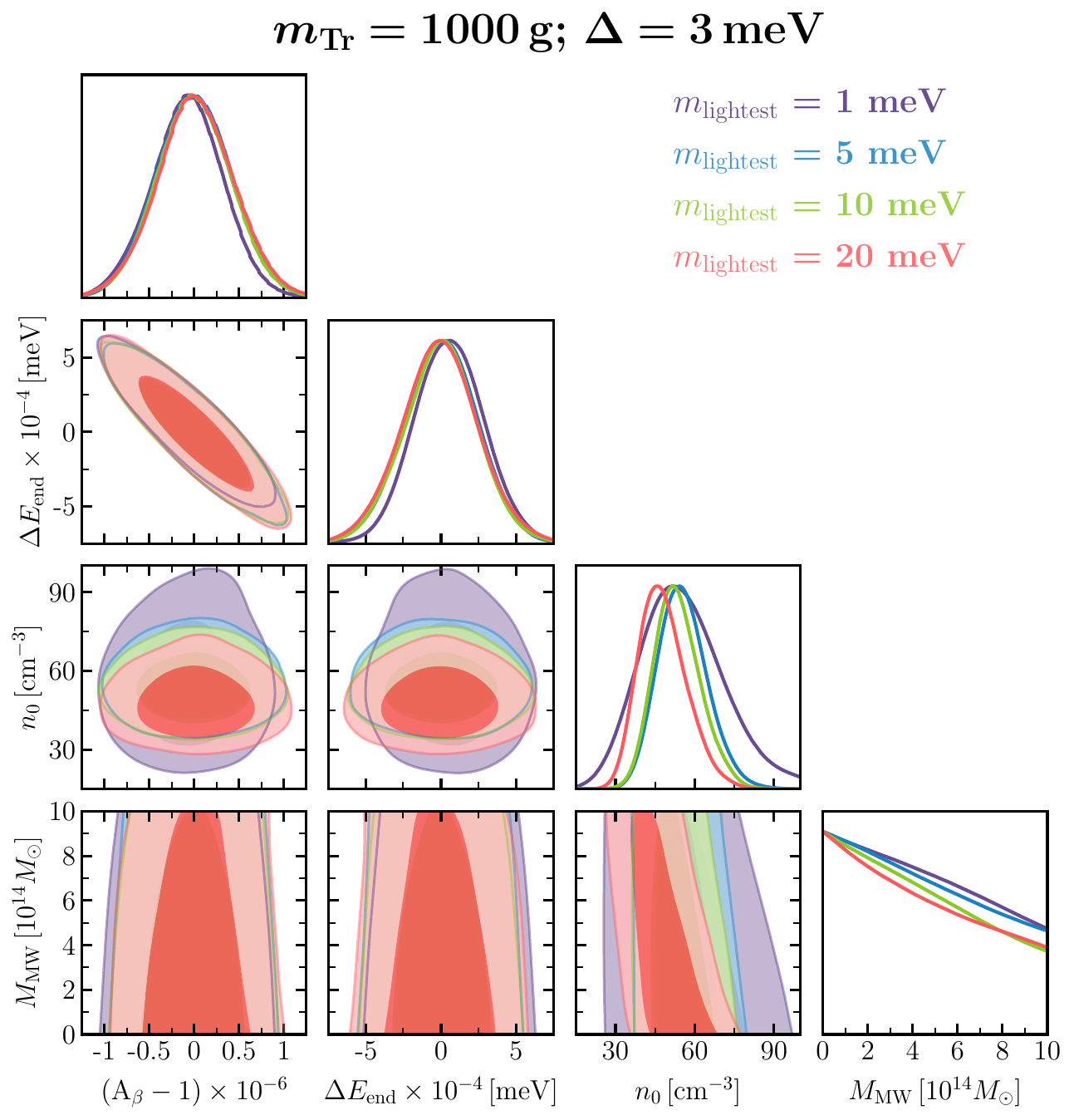}
    \includegraphics[width=0.495\linewidth]{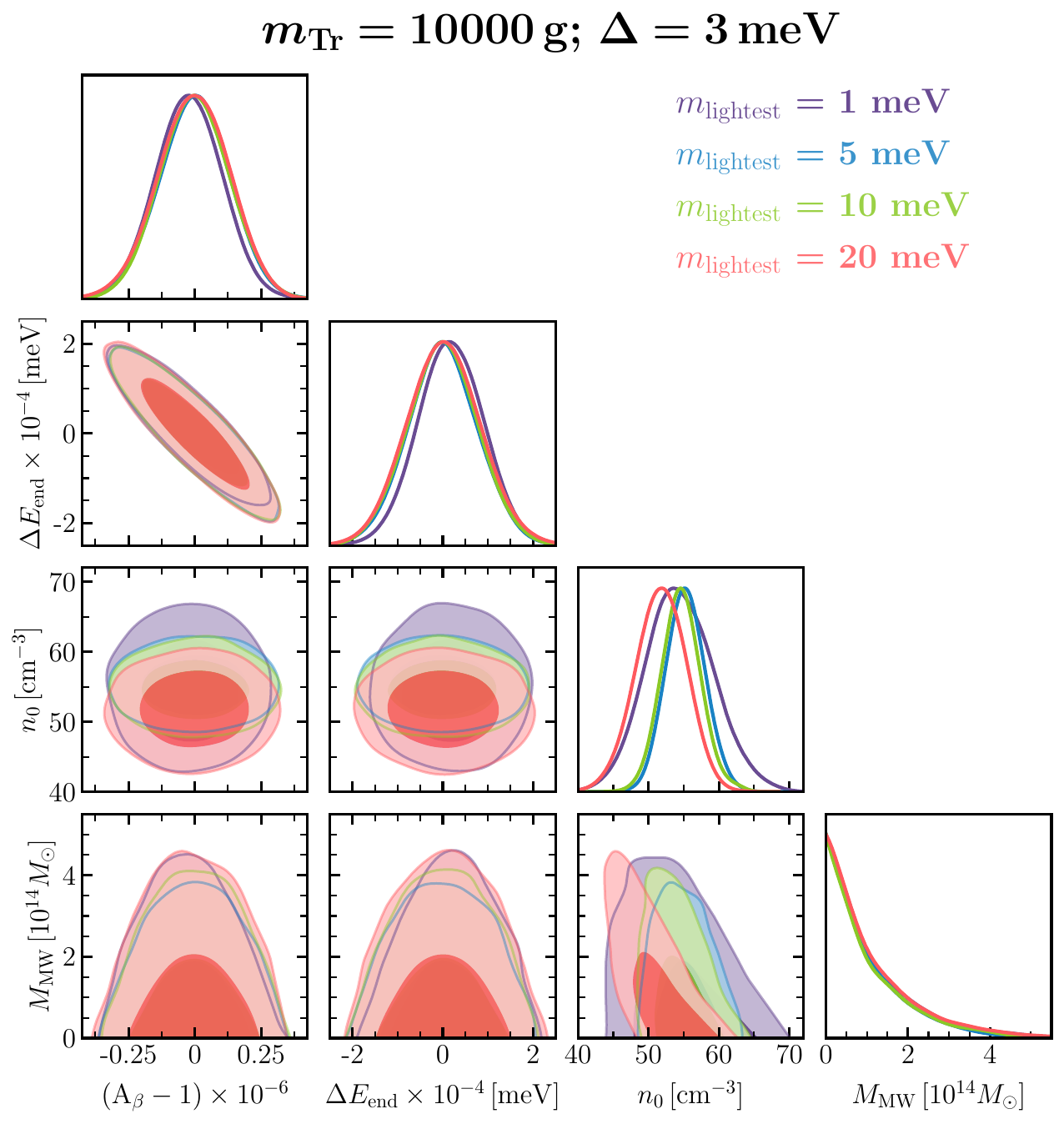}
    \caption{Corner plot showing the 68\% and 95\% C.L. bounds on the parameters in the case in which the target mass is assumed to be $m_\mathrm{Tr}=1000$ g (\textit{left}) and $m_\mathrm{Tr}=10000$ g (\textit{right}), while the experimental energy resolution is $\Delta=3$ meV.}
    \label{fig:delta3}
\end{figure}

\begin{figure}[t]
    \centering
    \includegraphics[width=0.495\linewidth]{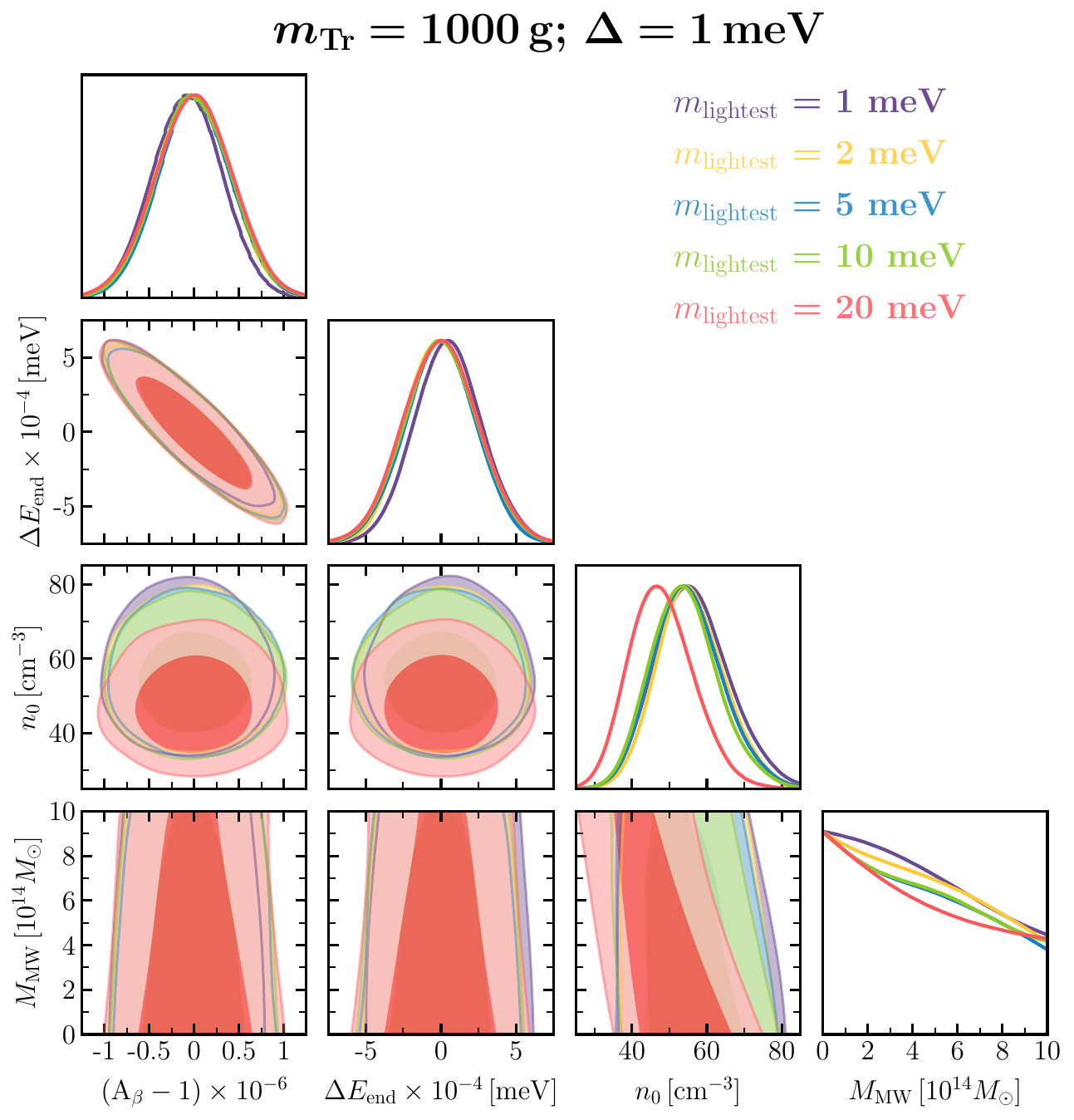}
    \includegraphics[width=0.495\linewidth]{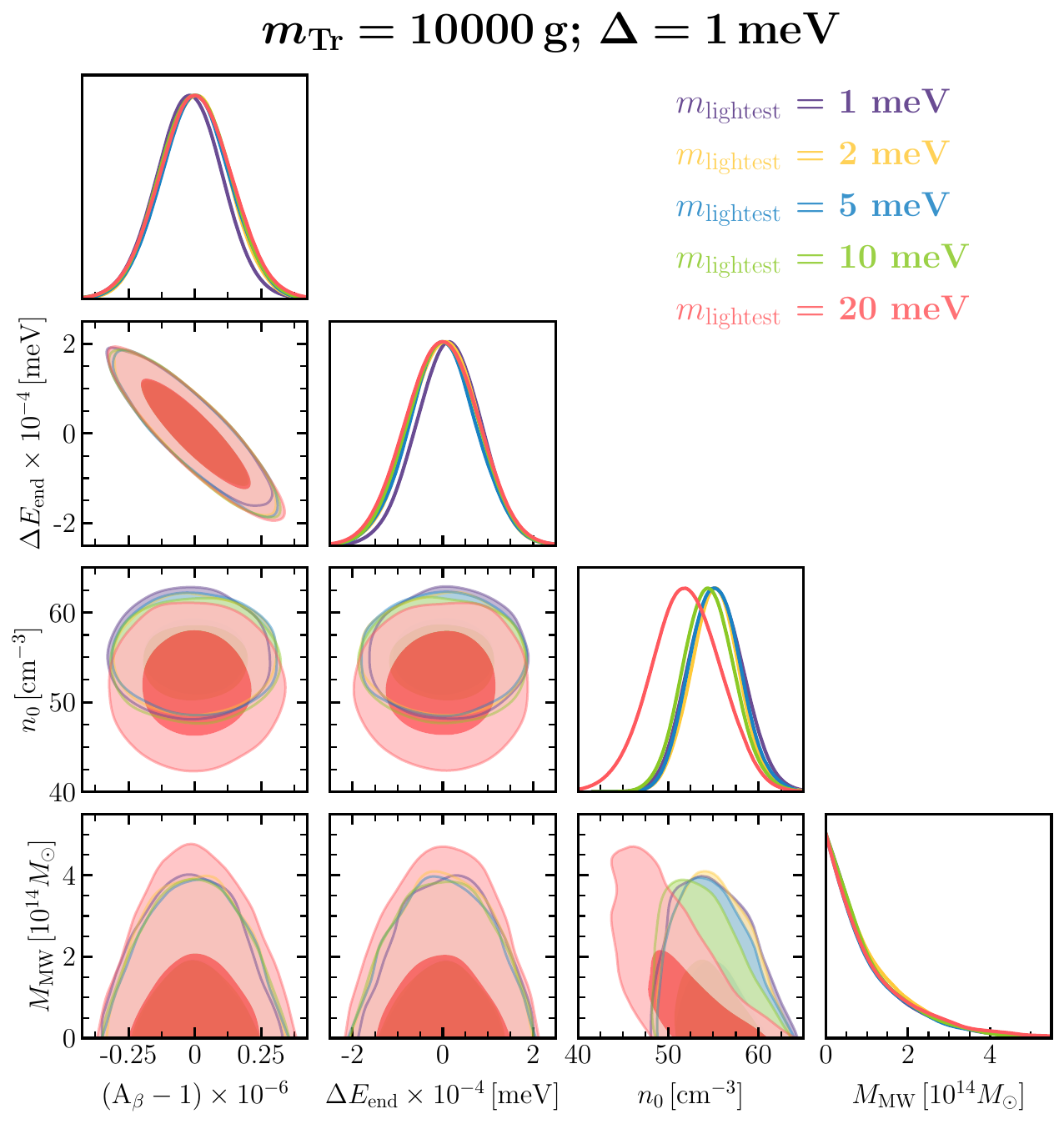}
    \caption{Corner plot showing the 68\% and 95\% C.L. bounds on the parameters in the case in which the target mass is assumed to be $m_\mathrm{Tr}=1000$ g (\textit{left}) and $m_\mathrm{Tr}=10000$ g (\textit{right}), while the experimental energy resolution is $\Delta=1$ meV.}
    \label{fig:delta1}
\end{figure}

Figures~\ref{fig:delta10} to~\ref{fig:delta1} and Table~\ref{tab:summarywithbeta} summarize the results obtained in the complete scenario, for all combinations of energy resolution ($\Delta$ = 1, 3, 10 meV), target mass ($m_\mathrm{Tr} = 10^3, 10^4$ g) and lightest neutrino mass ($m_\mathrm{lightest}=1,2,5,10,20$ meV) considered in this work. Note that $m_\mathrm{lightest}=2$ meV is considered only for $\Delta=1$ meV. Since $m_\mathrm{lightest}=1$ meV represents the lower bound of the prior, we wanted to investigate whether the worsening of the results, with respect to $m_\mathrm{lightest}=5$ meV could be related to this limitation imposed by our prior choice. We choose to perform this diagnostic only in the case of $\Delta=1$ meV because it seems to be the energy resolution providing the best results. Indeed, what we find is that the prior has an impact: since for $m_\mathrm{lightest}=2$ meV we get slightly better results than 1 meV, but still worse than 5 meV, this behaviour suggests that being close to the lower prior boundary may affect the parameter reconstruction.

Starting from the parameters related to the $\beta$-decay spectrum, we find that what mostly affects the determination of $(A_\beta -1)$ and $\Delta E_\mathrm{end}$ is the change in the target mass, because both parameters are determined by the statistics on the $\beta$-decay number of events, which is directly proportional to the target mass itself. Indeed, when we increase $m_\mathrm{Tr}$ from $10^3$ g to $10^4$ g, as a consequence of the increased statistics, we find a significant reduction of their uncertainties, which remains almost independent of changes in both the energy resolution and the lightest neutrino mass. We notice, for both $(A_\beta -1)$ and $\Delta E_\mathrm{end}$, a change in the best fit value considering the results obtained with $m_\mathrm{lightest}$ = 1 meV and those obtained with larger masses, which is a consequence of the lower bound of the prior of $m_\mathrm{lightest}$, as already discussed.

A similar trend can also be seen in the determination of the two parameters of most interest to this work: the local average neutrino density, $n_0$, and the dark matter halo mass of the Milky Way, $M_\mathrm{MW}$. In this case, there is also a stronger dependence on both the mass of the lightest neutrino state and on the energy resolution of the experiment, with an improvement in the determination of these parameters as $\Delta$ decreases. This is related to the fact that when neutrino masses are small and the energy resolution is smaller than the mass differences, we have the possibility to detect multiple C$\nu$B peaks and distinguish them from the $\beta$-decay spectrum, see Figure~\ref{fig:rate}).

Focusing first on $n_0$, we notice that, when passing from $\Delta$ = 10 meV to 3 meV, there is a significant improvement in the best fit, while going from 3 meV to 1 meV, the change is mostly in the uncertainties, which become smaller. In general, we notice that increasing the lightest neutrino mass improves the constraint, because the number of events grows with $m_\nu$ and the corresponding increase in the clustering factor, but when we pass from $m_\mathrm{lightest}=10$ meV to 20 meV, the results slightly worsen, probably due to the difficulties of resolving the neutrino capture peaks, which become more degenerate and hence harder to distinguish. 

Finally, concerning the key parameter of interest, $M_\mathrm{MW}$, we see that, under these conditions, it is basically impossible to put a bound on the DM halo mass of the Milky Way. Moreover, the upper limits we obtain are still a few orders of magnitudes away from current determinations (see Section~\ref{sec:MMW}). We notice a strong dependence on the target mass: as a matter of fact, when we consider $m_\mathrm{Tr}=10^3$ g, we are basically recovering the full prior range (i.e.\ $M_\mathrm{MW}\lesssim9\times10^{14}M_\odot$), but when we increase it to $10^4$ g, the upper limit reduces to approximately $M_\mathrm{MW}\lesssim3\times10^{14}M_\odot$. Despite this improvement, the constraints we are obtaining still remain $\sim2$ orders of magnitude above the values inferred from astrophysical probes. The weak sensitivity of an enhanced PTOLEMY-like experiment reflects the degeneracy between the clustering contribution and the parameters governing the $\beta$-decay spectrum, together with the anti-correlation between $n_0$ and $M_\mathrm{MW}$ visible in Figures~\ref{fig:delta10} to~\ref{fig:delta1}. These effects make it difficult to isolate the capture contribution within the total spectrum. For this reason, we decided to consider a simplified scenario in which we fix the $\beta$-decay spectrum: in this way, we can check whether the $\beta$-decay parameters play a role or if the weak sensitivity is mainly due to the small number of capture events, and to explore more optimistic setups.

\begin{table}[tbp]
\centering\scriptsize\addtolength{\tabcolsep}{+0.5pt}
\def\arraystretch{1.5}
\begin{tabular}{cccccc}
\textbf{Parameter} & \textbf{1 meV} & \textbf{2 meV} & \textbf{5 meV} & \textbf{10 meV} & \textbf{20 meV} \\\hline\hline
\multicolumn{6}{c}{$\boldsymbol{\Delta=10 \, \mathrm{meV}; \, m_\mathrm{Tr}=1000 \, \mathrm{g}}$} \\ \hline\hline
{\boldmath$(\mathrm{A}_\beta -1)\times 10^7$} & $-1.28^{+8.10}_{-7.52}$ & --- & $-0.48^{+8.87}_{-7.81}$ & $-0.45^{+8.54}_{-8.01}$ & $0.25^{+8.45}_{-8.80}$ \\
{\boldmath$\Delta E_\mathrm{end}\times10^4 \, [\mathrm{meV}]$} & $0.91^{+4.50}_{-4.72}$ & --- & $0.13^{+4.86}_{-5.19}$ & $0.20^{+4.91}_{-5.05}$ & $-0.12^{+5.39}_{-5.24}$ \\
{\boldmath$m_\mathrm{lightest} \, [\mathrm{meV}]$} & $< 1.04$ & --- & $5.00035^{+0.00807}_{-0.00892}$ & $10.00022^{+0.00460}_{-0.00492}$ & $20.00003^{+0.00266}_{-0.00292}$ \\
{\boldmath$n_0 \, [\mathrm{cm}^{-3}]$} & $<65.4$ & --- & $<47.9$ & $51.6^{+24.1}_{-18.0}$ & $45.4^{+20.7}_{-14.0}$ \\
{\boldmath$\mathrm{M}_\mathrm{MW} \, [10^{14}M_\odot]$} & $<9.35$ & --- & $<9.31$ & $<9.26$ & $<9.25$ \\ \hline\hline
\multicolumn{6}{c}{$\boldsymbol{\Delta=10 \, \mathrm{meV}; \, m_\mathrm{Tr}=10000 \, \mathrm{g}}$} \\\hline\hline
{\boldmath$(\mathrm{A}_\beta -1)\times 10^7$} & $-0.33^{+2.44}_{-2.51}$ & --- & $0.08^{+2.63}_{-2.75}$ & $0.13^{+2.61}_{-2.72}$ & $0.03^{+2.68}_{-2.75}$ \\
{\boldmath$\Delta E_\mathrm{end}\times10^4 \, [\mathrm{meV}]$} & $0.26^{+1.47}_{-1.2}$ & --- & $0.0\pm1.6$ & $-0.08^{+1.63}_{-1.54}$ & $0.05^{+1.64}_{-1.70}$ \\
{\boldmath$m_\mathrm{lightest} \, [\mathrm{meV}]$} & $< 1.01$ & --- & $5.00002^{+0.00263}_{-0.00272}$ & $10.00000^{+0.00146}_{-0.00149}$ & $20.00001^{+0.00087}_{-0.00088}$ \\
{\boldmath$n_0 \, [\mathrm{cm}^{-3}]$} & $23.3^{+39.6}_{-15.5}$ & --- & $44.8^{+24.8}_{-21.9}$ & $54.34^{+6.94}_{-6.80}$ & $52.26^{+7.00}_{-7.74}$ \\
{\boldmath$\mathrm{M}_\mathrm{MW} \, [10^{14}M_\odot]$} & $<9.06$ & --- & $<5.79$ & $<3.14$ & $<3.53$ \\\hline\hline
\multicolumn{6}{c}{$\boldsymbol{\Delta=3 \, \mathrm{meV}; \, m_\mathrm{Tr}=1000 \, \mathrm{g}}$} \\\hline\hline
{\boldmath$(\mathrm{A}_\beta -1)\times 10^7$} & $-0.81^{+7.90}_{-7.97}$ & --- & $-0.36^{+8.50}_{-7.83}$ & $-0.37^{+8.65}_{-7.90}$ & $-0.27^{+8.97}_{-8.11}$ \\
{\boldmath$\Delta E_\mathrm{end}\times10^4 \, [\mathrm{meV}]$} & $0.58^{+4.61}_{-4.54}$ & --- & $0.14^{+4.68}_{-5.01}$ & $0.08^{+4.72}_{-5.01}$ & $-0.06^{+5.12}_{-5.19}$ \\
{\boldmath$m_\mathrm{lightest} \, [\mathrm{meV}]$} & $< 1.023$ & --- & $5.0000^{+0.0057}_{-0.0058}$ & $10.0000^{+0.0033}_{-0.0032}$ & $19.99994^{+0.00195}_{-0.00191}$ \\
{\boldmath$n_0 \, [\mathrm{cm}^{-3}]$} & $51.7^{+35.3}_{-25.5}$ & --- & $54.1^{+20.1}_{-16.3}$ & $51.8^{+19.6}_{-14.6}$ & $40.6^{+20.4}_{-14.5}$ \\
{\boldmath$\mathrm{M}_\mathrm{MW} \, [10^{14}M_\odot]$} & $<9.28$ & --- & $<9.28$ & $<9.18$ & $<9.24$ \\ \hline\hline
\multicolumn{6}{c}{$\boldsymbol{\Delta=3 \, \mathrm{meV}; \, m_\mathrm{Tr}=10000 \, \mathrm{g}}$} \\\hline\hline
{\boldmath$(\mathrm{A}_\beta -1)\times 10^7$} & $-0.25^{+2.48}_{-2.44}$ & --- & $0.04^{+2.50}_{-2.64}$ & $-0.03^{+2.60}_{-2.48}$ & $0.00^{+2.60}_{-2.70}$ \\
{\boldmath$\Delta E_\mathrm{end}\times10^4 \, [\mathrm{meV}]$} & $0.13^{+1.48}_{-1.38}$ & --- & $-0.02^{+1.55}_{-1.49}$ & $0.01^{+1.51}_{-1.55}$ & $0.02\pm1.60$ \\
{\boldmath$m_\mathrm{lightest} \, [\mathrm{meV}]$} & $< 1.0075$ & --- & $4.9999^{+0.0019}_{-0.0017}$ & $10.000\pm0.001$ & $20.0000\pm0.0006$ \\
{\boldmath$n_0 \, [\mathrm{cm}^{-3}]$} & $53.5^{+10.7}_{-8.4}$ & --- & $55.1^{+5.8}_{-5.3}$ & $54.5^{+5.8}_{-5.6}$ & $51.8^{+7.0}_{-7.2}$ \\
{\boldmath$\mathrm{M}_\mathrm{MW} \, [10^{14}M_\odot]$} & $<3.35$ & --- & $<2.94$ & $<3.19$ & $< 3.45$ \\\hline\hline
\multicolumn{6}{c}{$\boldsymbol{\Delta=1 \, \mathrm{meV}; \, m_\mathrm{Tr}=1000 \, \mathrm{g}}$} \\\hline\hline
{\boldmath$(\mathrm{A}_\beta -1)\times 10^7$} & $-0.82^{+7.73}_{-7.58}$ & $-0.39^{+8.26}_{-7.64}$ & $-0.36^{+8.39}_{-7.36}$ & $-0.65^{+8.76}_{-7.45}$ & $0.15^{+8.17}_{-8.56}$ \\
{\boldmath$\Delta E_\mathrm{end}\times10^4 \, [\mathrm{meV}]$} & $0.44^{+4.59}_{-4.38}$ & $-0.06^{+4.71}_{-4.39}$ & $-0.02^{+4.56}_{-4.62}$ & $-0.13^{+4.94}_{-4.65}$ & $0.03^{+4.91}_{-4.88}$ \\
{\boldmath$m_\mathrm{lightest} \, [\mathrm{meV}]$} & $< 1.0154$ & $2.0001^{+0.0086}_{-0.0089}$ & $5.0000^{+0.0042}_{-0.0043}$ & $10.0000^{+0.0026}_{-0.0025}$ & $20.0000^{+0.0016}_{-0.0015}$ \\
{\boldmath$n_0 \, [\mathrm{cm}^{-3}]$} & $55.0^{+21.3}_{-17.4}$ & $54.3^{+19.9}_{-15.7}$ & $53.9^{+20.0}_{-16.5}$ & $53.2^{+19.2}_{-16.4}$ & $46.6^{+18.7}_{-14.9}$ \\
{\boldmath$\mathrm{M}_\mathrm{MW} \, [10^{14}M_\odot]$} & $<9.23$ & $<9.22$ & $<9.21$ & $<9.25$ & $<9.30$ \\ \hline\hline
\multicolumn{6}{c}{$\boldsymbol{\Delta=1 \, \mathrm{meV}; \, m_\mathrm{Tr}=10000 \, \mathrm{g}}$}\\ \hline\hline
{\boldmath$(\mathrm{A}_\beta -1)\times 10^7$} & $-0.19^{+2.44}_{-2.47}$ & $0.07^{+2.38}_{-2.54}$ & $-0.02^{+2.56}_{-2.47}$ & $0.01^{+2.57}_{-2.55}$ & $0.01^{+2.67}_{-2.61}$ \\
{\boldmath$\Delta E_\mathrm{end}\times10^4 \, [\mathrm{meV}]$} & $0.14^{+1.39}_{-1.43}$ & $0.07^{+1.41}_{-1.52}$ & $-0.02^{+1.51}_{-1.46}$ & $-0.01^{+1.51}_{-1.48}$ & $0.00^{+1.53}_{-1.57}$ \\
{\boldmath$m_\mathrm{lightest} \, [\mathrm{meV}]$} & $< 1.0048$ & $2.0000^{+0.0027}_{-0.0028}$ & $5.0000^{+0.0013}_{-0.0014}$ & $10.0000\pm0.0008$ & $20.0000\pm0.0005$ \\
{\boldmath$n_0 \, [\mathrm{cm}^{-3}]$} & $55.2^{+6.1}_{-5.6}$ & $55.3^{+5.3}_{-5.5}$ & $55.1^{+5.7}_{-5.3}$ & $54.4^{+5.8}_{-5.4}$ & $51.8^{+7.8}_{-7.4}$ \\
{\boldmath$\mathrm{M}_\mathrm{MW} \, [10^{14}M_\odot]$} & $<3.07$ & $< 3.06$ & $<2.97$ & $<2.99$ & $<3.54$ \\
\hline
\end{tabular}
\caption{Table summarising the 95\% C.L. bounds on the parameters in the case of the complete scenario. We fix the energy resolution of PTOLEMY to be $\Delta=10, 3, 1$ meV and we present both the case in which we assume the experiment to be made of 1000 g and 10000 g of Tritium. The different columns represent different fiducial values of $m_\mathrm{lightest}$, as written in the headers of each column.}
\label{tab:summarywithbeta}
\end{table}

\subsection{Simplified scenario}

As explained in Section~\ref{sec:methodology}, we consider a simplified scenario to see how much the degeneracies of the $\beta$-decay spectrum impact the determination of $M_\mathrm{MW}$. We also explore non-realistic experimental setups to test whether there exist conditions under which we could be sensitive to $M_\mathrm{MW}$.

\begin{figure}[tbp]
    \centering
    \includegraphics[width=0.5\linewidth]{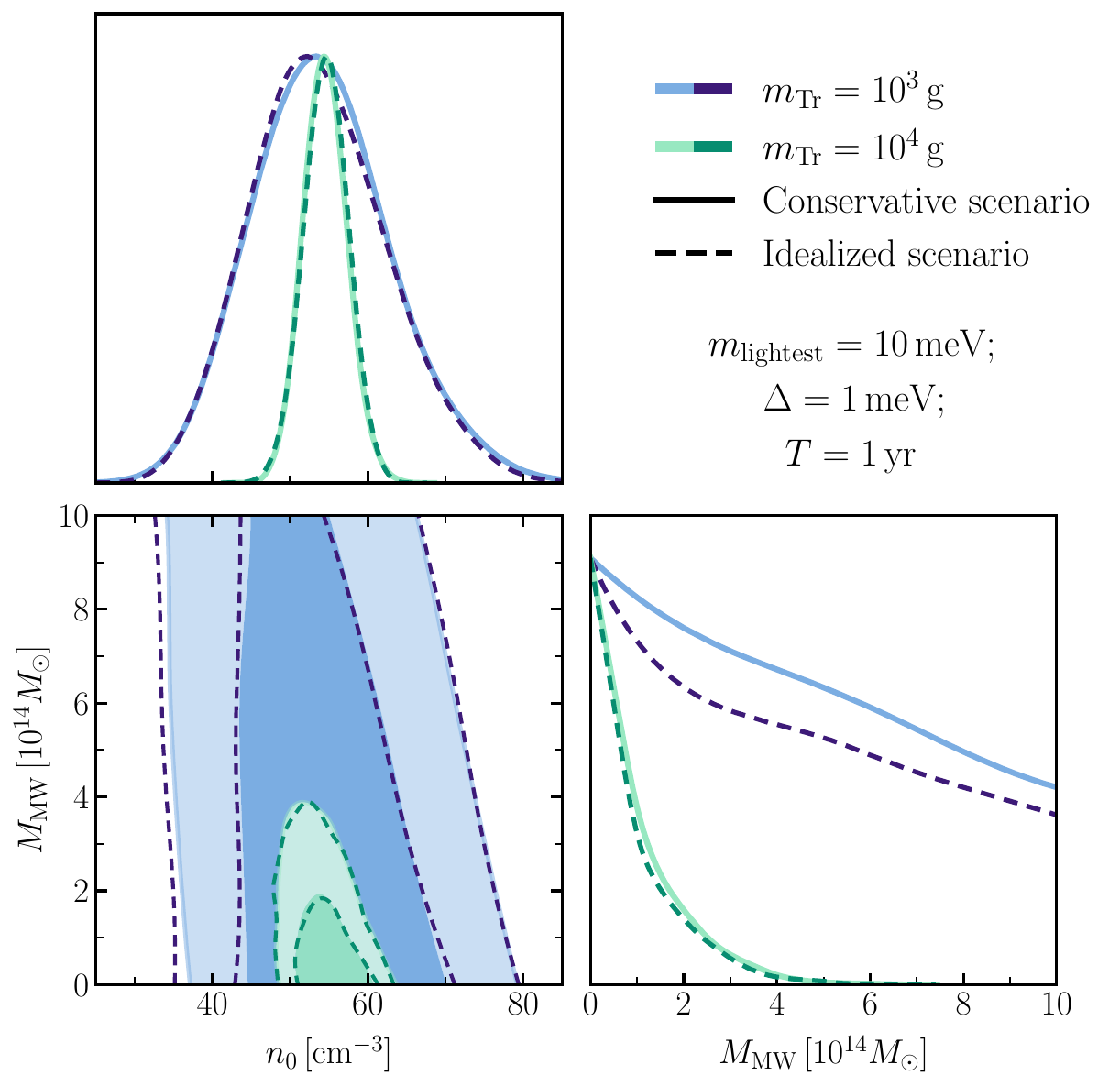}
    \caption{Corner plot comparing the results obtained, for two specific experimental configurations, in the complete (full contours; solid lines) and in the simplified(empty contours; dashed lines) scenarios. Nevertheless, this remains true for all the combinations considered in this work.}
    \label{fig:comparison}
\end{figure}

As a consistency check, we first run some analyses to compare with the results of the complete scenario. The results are shown in Figure~\ref{fig:comparison}, where it is clear that fixing all the parameters related to the $\beta$-decay does not significantly change the results. This shows that the degeneracy with the $\beta$-decay spectrum is not actually limiting the sensitivity, but it is mostly a limitation related to statistics (i.e.\ exposure and target mass). The main difference is the rapidity of convergence of the Monte Carlo analysis: as we removed degeneracies between parameters, we are able to test more scenarios in a shorter time, since convergence is now faster, and the results are reliable given that we do not expect significant changes with respect to a full analysis. 

\begin{table}[!htbp]
\centering\footnotesize
\renewcommand{\arraystretch}{1.25}
\setlength{\tabcolsep}{9pt}
\resizebox{\textwidth}{!}{
\begin{tabular}{ccccc||cc}
\hline
 & \multirow{2}{*}{\boldmath$m_\mathrm{tr} \, [\mathrm{g}]$} & \multirow{2}{*}{\boldmath$\Delta \, [\mathrm{meV}]$} & \multicolumn{2}{c||}{$m_\mathrm{lightest}=10 \, \mathrm{meV}$} & \multicolumn{2}{c}{$m_\mathrm{lightest}=1 \, \mathrm{meV}$} \\
 & & & {\boldmath$M_\mathrm{MW} \, [10^{13}M_\odot]$} & {\boldmath$n_0 \, [\mathrm{cm}^{-3}]$} & {\boldmath$M_\mathrm{MW} \, [10^{13}M_\odot]$} & {\boldmath$n_0 \, [\mathrm{cm}^{-3}]$} \\
\hline
\multirow{6}{*}{\rotatebox[origin=c]{90}{\boldmath$T=5\,\mathrm{yr}$}}
 & \multirow{3}{*}{$10^4$} & 10 & $< 6.10$ & $55.55^{+2.41}_{-2.59}$ & $< 6.62$ & $55.70^{+2.55}_{-2.36}$ \\
 & & 3 & $< 6.95$ & $55.38^{+2.79}_{-2.50}$ & $< 6.79$ & $55.75^{+2.56}_{-2.56}$ \\
 & & 1 & $< 6.53$ & $55.47^{+2.65}_{-2.68}$ & $< 6.63$ & $55.86^{+2.39}_{-2.50}$ \\[2pt]
 & \multirow{3}{*}{$10^5$} & 10 & $<1.23$ & $55.89^{+0.82}_{-0.84}$ & $< 1.20 \, \,(0.263^{+0.318}_{-0.260})$ & $55.95^{+0.82}_{-0.79}$ \\
 & & 3 & $<1.21$ & $55.93^{+0.78}_{-0.87}$ & $< 1.20$ & $55.96^{+0.79}_{-0.80}$ \\
 & & 1 & $<1.10$ & $55.90^{+0.80}_{-0.80}$ & $< 1.24$ & $55.95^{+0.76}_{-0.77}$ \\ \hline
\multirow{6}{*}{\rotatebox[origin=c]{90}{\boldmath$T=10\,\mathrm{yr}$}}
 & \multirow{3}{*}{$10^4$} & 10 & $<4.37$ & $55.56^{+1.83}_{-1.75}$ & $< 4.24$ & $55.88^{+1.77}_{-1.88}$ \\
 & & 3 & $<4.12$ & $55.64^{+1.82}_{-1.76}$ & $< 4.13$ & $55.69^{+1.83}_{-1.68}$ \\
 & & 1 & $<4.23$ & $55.63^{+1.84}_{-1.80}$ & $< 4.27$ & $55.78^{+1.73}_{-1.65}$ \\[2pt]
 & \multirow{3}{*}{$10^5$} & 10 & $<0.748 \, \, (0.267^{+0.206}_{-0.224})$ & $55.92^{+0.56}_{-0.57}$ & $<0.748 \, \, (0.177^{+0.262}_{-0.142})$ & $56.01^{+0.52}_{-0.57}$ \\
 & & 3 & $<0.747 \, \, (0.202^{+0.239}_{-0.164})$ & $55.99^{+0.54}_{-0.61}$ & $< 0.715 \, \, (0.193^{+0.248}_{-0.151})$ & $55.98^{+0.55}_{-0.56}$ \\
 & & 1 & $<0.733 \, \, (0.208^{+0.238}_{-0.168})$ & $55.94^{+0.57}_{-0.58}$ & $< 0.717 \, \, (0.245^{+0.195}_{-0.188})$ & $55.99^{+0.54}_{-0.59}$ \\
\hline
\end{tabular}}
\caption{Table showing the 95\% C.L. bounds on the DM halo mass of the Milky Way in the case of fixing the $\beta$-spectrum information. Additionally, we report the 68\% C.L. bound, when present, for $M_\mathrm{MW}$. We consider different scenarios corresponding to different combinations of the values of the parameters corresponding to the detector mass $m_\mathrm{Tr}$, the exposure time $T$, and the energy resolution of the experiment $\Delta$. While we always assume the normal ordering, we choose two different values for the mass of the lightest neutrino state $m_\mathrm{lightest}$.}
\label{tab:summarynobeta}
\end{table}

\begin{figure}[!htbp]
    \centering
    \includegraphics[width=\linewidth]{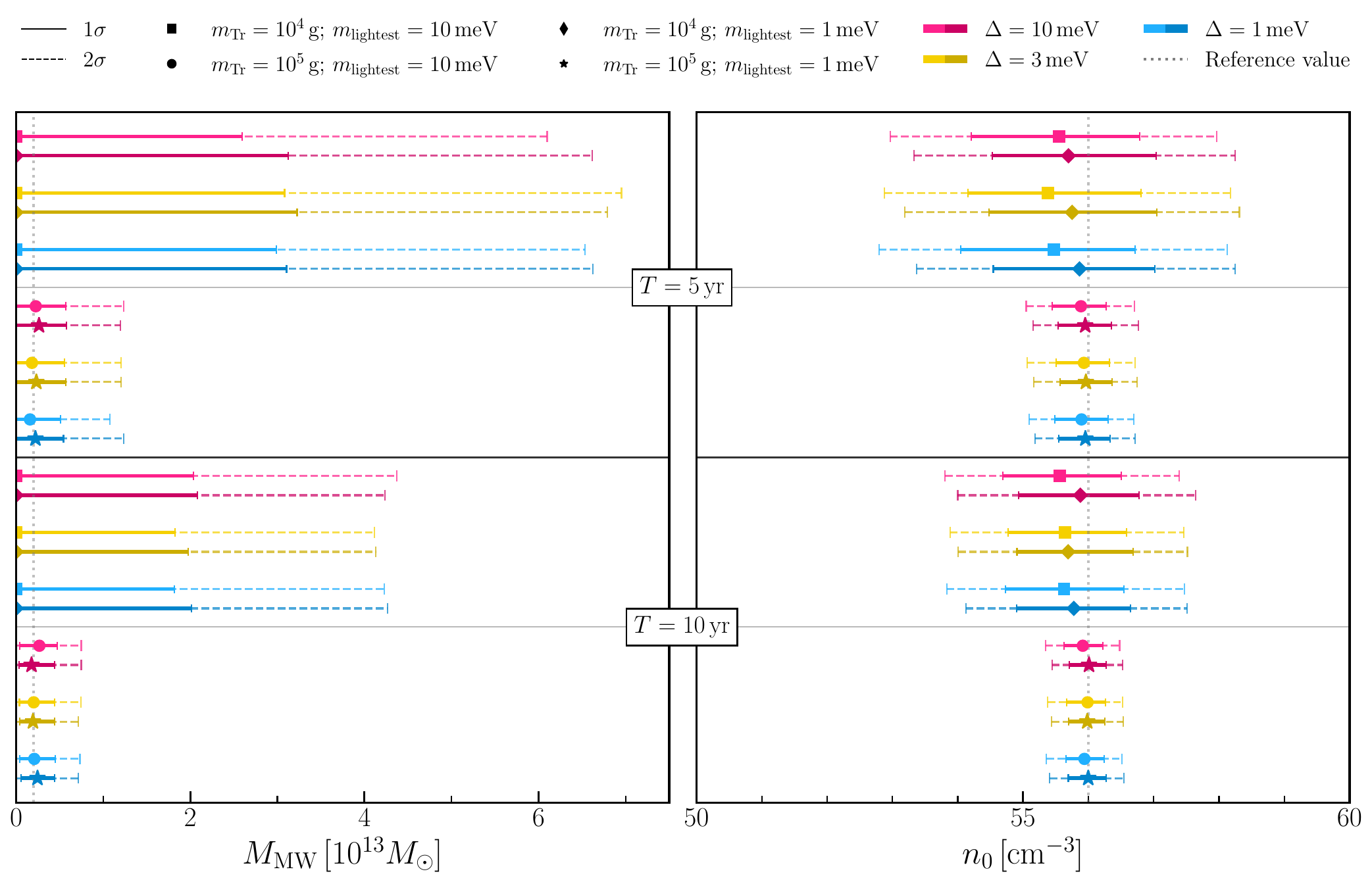}
    \caption{Summary of 68\% and 95\% C.L. bounds on the DM halo mass of the Milky Way and on the average neutrino density $n_0$, in the case of fixing the $\beta$-spectrum information for different experimental configurations, based on different values of detector mass $m_\mathrm{Tr}$, energy resolution $\Delta$ and exposure time $T$. Specifically, ($\blacksquare$, $\blacklozenge$) and ($\bullet$, $\star$) correspond respectively to $m_\mathrm{Tr}=10^4$ g and $m_\mathrm{Tr}=10^5$ g, while different energy resolutions correspond to different colors, $\Delta=1$ (blue), 3 (yellow), 10 (pink) meV. Darker shades correspond to $m_\mathrm{lightest}=1$ meV ($\blacklozenge$, $\star$), while lighter shades correspond to $m_\mathrm{lightest}=10$ meV ($\blacksquare$, $\bullet$). Finally, the top panels correspond to an exposure of $T=5$ years, while bottom ones correspond to $T=10$ years. We always assume the normal ordering. We report also the fiducial values in dotted vertical gray lines, $M_\mathrm{MW}=2.03\times10^{12}M_\odot$ and $n_0=56$ cm$^{-3}$.}
    \label{fig:summarynobeta}
\end{figure}

Figure~\ref{fig:summarynobeta} and Table~\ref{tab:summarynobeta} summarize the bounds obtained for the different experimental configurations under consideration. In this plot we highlight how the degeneracy between $M_\mathrm{MW}$ and $n_0$ is affected by the change in the mass of the lightest neutrino state. Given that now we are not sampling over $m_\mathrm{lightest}$, there is no more a prior effect for $m_\mathrm{lightest}$ = 1 meV, and the results obtained are in agreement with those obtained for $m_\mathrm{lightest}$ = 10 meV. There is no significant dependence on the energy resolution $\Delta$ provided it is sufficiently small to decouple the neutrino capture peaks\footnote{The reduced dependence on the energy resolution is related to the fact that, having fixed the $\beta$-decay part of the spectrum, its tail is known.}, while increasing both the exposure time, $T$, and the target mass, $m_\mathrm{Tr}$, leads to a significant improvement in the results. Indeed, if we would be able to have a detector made of $m_\mathrm{Tr}=10^5$ g (while the PTOLEMY plan is to reach 100~g of tritium \cite{PTOLEMY:2018jst}) and take data for $T=10$ yrs, we would obtain a closed 68\% interval, but still an upper limit at 95\% for $M_\mathrm{MW}$. The best result is obtained for $\Delta=3$ meV and $m_\mathrm{lightest}=10$ meV, where we find $M_\mathrm{MW}=(2.02^{+2.39}_{-1.64})\times10^{12}M_\odot$. 

A similar comment can be made for $n_0$, for which the increase in both target mass and exposure time leads to a reduction of the uncertainties associated with its determination, with little impact on the best fit itself. The best reconstruction is obtained for $\Delta=10$ meV and $m_\mathrm{lightest}=1$ meV, where we find $n_0=56.01^{+0.52}_{-0.57}$ cm$^{-3}$.

\begin{figure}[!htbp]
    \centering
    \includegraphics[width=0.75\linewidth]{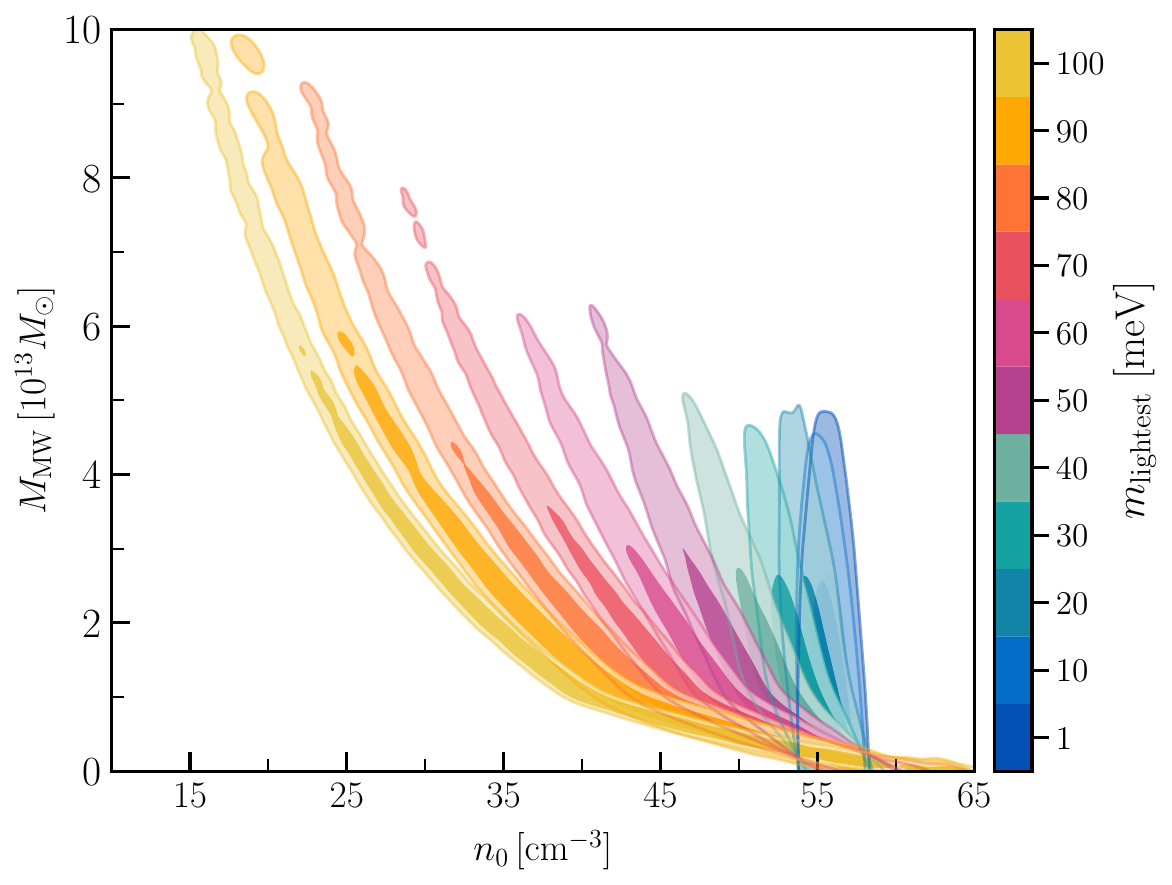}
    \caption{68\% and 95\% C.L. contours on the DM halo mass of the Milky Way and on the average neutrino density $n_0$, in the case of fixing the $\beta$-spectrum information for a specific experimental configuration. Specifically, we consider that an experiment with $m_\mathrm{Tr}=10^5$ g of Tritium and an energy resolution of $\Delta=3$ meV will take data for $T=$1 year. While we always assume the normal ordering, we explore the sensitivity to the mass of the lightest neutrino state, considering different values for $m_\mathrm{lightest}$. Note that to obtain these results, we consider a reduced prior on $M_\mathrm{MW}$, cutting it at $10^{14}$.}
    \label{fig:degeneracy}
\end{figure}

\begin{table}[!htbp]
\centering\small\addtolength{\tabcolsep}{+0.5pt}
\def\arraystretch{1.25}
\begin{tabular}{ccc}
\multicolumn{3}{c}{$\boldsymbol{\Delta=3 \, \mathrm{meV}; \, \, m_\mathrm{Tr}=10^5 \, \mathrm{g}; \, \, T=10 \, \mathrm{yr}}$}\\
\hline
{\boldmath$m_\mathrm{lightest} \, [\mathrm{meV}]$} & {\boldmath$\mathrm{M}_\mathrm{MW} \, [10^{12}M_\odot]$} & {\boldmath$n_0 \, [\mathrm{cm}^{-3}]$} \\
\hline
1 & $< 7.38 \, (2.25^{+2.03}_{-2.02})$ & $55.99^{+0.57}_{-0.58}$ \\
10 & $< 7.28 \, (1.78^{+2.60}_{-1.39})$ & $55.97^{+0.56}_{-0.62}$ \\
20 & $< 7.33 \, (2.09^{+2.12}_{-1.92})$ & $55.88^{+0.72}_{-0.82}$ \\
30 & $< 7.31 \, (2.42^{+2.02}_{-1.96})$ & $55.82^{+1.14}_{-1.41}$ \\
40 & $< 7.32 \, (2.03^{+2.45}_{-1.53})$ & $55.68^{+1.74}_{-2.27}$ \\
50 & $< 7.44 \, (1.66^{+2.71}_{-1.20})$ & $55.73^{+2.52}_{-3.60}$ \\
60 & $< 7.47 \, (2.16^{+2.07}_{-2.03})$ & $55.54^{+3.71}_{-4.96}$ \\
70 & $< 7.53 \, (1.71^{+2.72}_{-1.22})$ & $55.76^{+4.35}_{-6.93}$ \\
80 & $< 8.04 \, (1.82^{+2.47}_{-1.64})$ & $55.52^{+6.05}_{-9.45}$ \\
90 & $< 8.19 \, (1.88^{+2.52}_{-1.58})$ & $55.33^{+8.07}_{-11.43}$ \\
100 & $< 8.64 \, (1.95^{+2.52}_{-1.77})$ & $54.93^{+9.75}_{-14.23}$ \\
\hline
\hline
\end{tabular}
\caption{Table showing the 95\% C.L. bounds on the DM halo mass of the Milky Way and on the average neutrino density $n_0$, in the case of fixing the $\beta$-spectrum information for a specific experimental configuration. Specifically, we consider that an experiment with $m_\mathrm{Tr}=10^5$ g of Tritium and an energy resolution of $\Delta=3$ meV will take data for $T=$10 years. Additionally, we report the 68\% C.L. bound, when present, for $M_\mathrm{MW}$. While we always assume the normal ordering, we explore the sensitivity to the mass of the lightest neutrino state, considering different values for $m_\mathrm{lightest}$. Note that to obtain these results, we consider a reduced prior on $M_\mathrm{MW}$, cutting it at $10^{14}$~$M_\odot$.}
\label{tab:nobeta_10yr_cut_bounds}
\end{table}

\begin{figure}[!htbp]
    \centering
    \includegraphics[width=\linewidth]{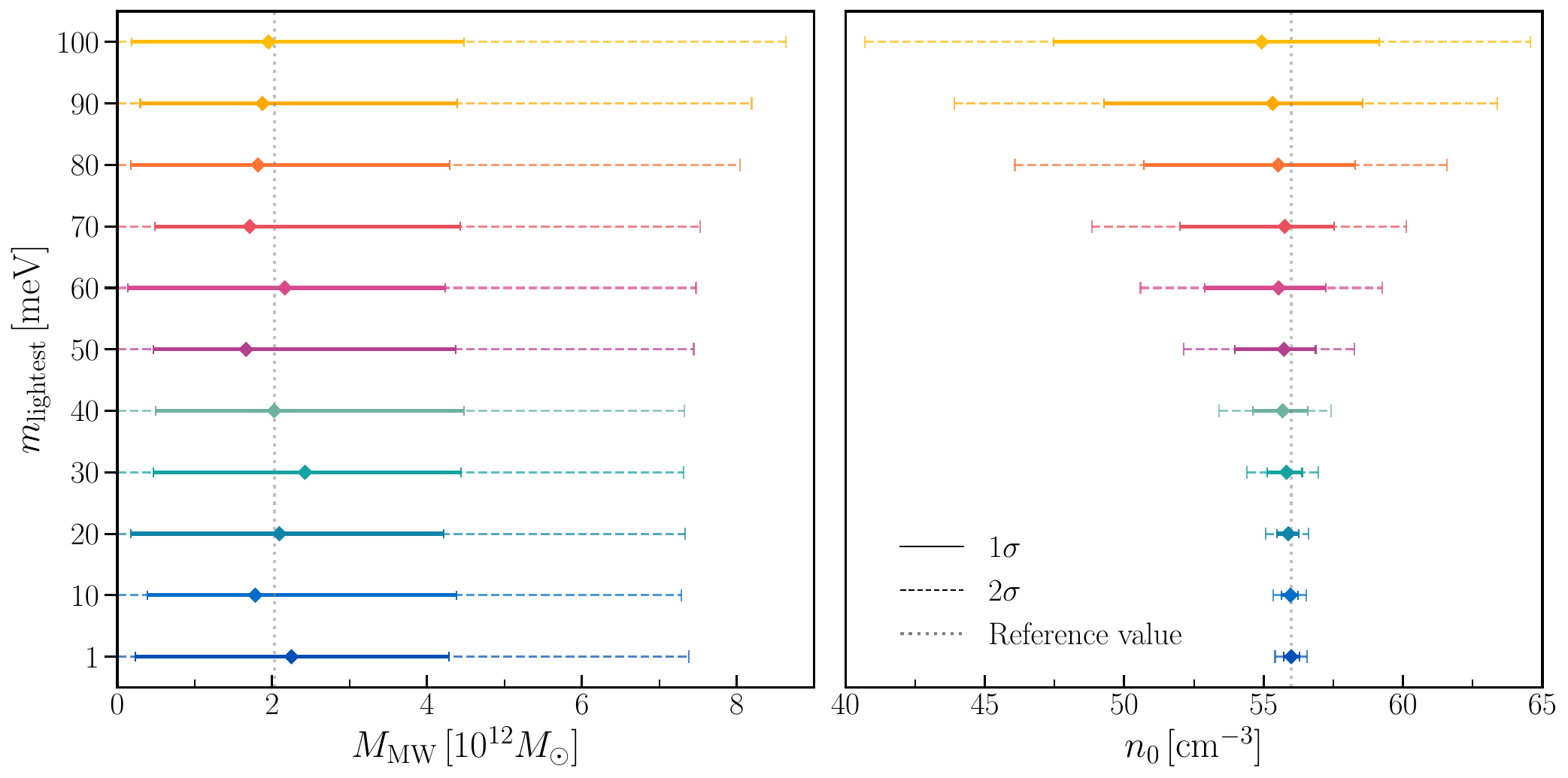}
    \caption{Summary of 68\% and 95\% C.L. bounds on the DM halo mass of the Milky Way and on the average neutrino density $n_0$, in the case of fixing the $\beta$-spectrum information for a specific experimental configuration. Specifically, we consider that an experiment with $m_\mathrm{Tr}=10^5$ g of Tritium and an energy resolution of $\Delta=3$ meV will take data for $T=$10 years. While we always assume the normal ordering, we explore the sensitivity to the mass of the lightest neutrino state, considering different values for $m_\mathrm{lightest}$. Note that to obtain these results, we consider a reduced prior on $M_\mathrm{MW}$, cutting it at $10^{14}$. We report also the fiducial values in dotted vertical gray lines, $M_\mathrm{MW}=2.03\times10^{12}M_\odot$ and $n_0=56$ cm$^{-3}$.}
    \label{fig:nobeta_10yr_cut_bounds}
\end{figure}

While for the analyses in the previous section we only considered $m_\mathrm{lightest}=1,10$ meV, here we chose to consider the impact of changing this parameter only on a specific experimental configuration, $\Delta=3$ meV and $m_\mathrm{Tr}=10^5$ g, and considering a reduced prior on $M_\mathrm{MW}<10^{14}M_\odot$. The choice of these values is determined by the results presented in Figure~\ref{fig:summarynobeta}. We do it considering both $T=1$ yr (see Figure~\ref{fig:degeneracy}) and $T=10$ yrs (see Figure~\ref{fig:nobeta_10yr_cut_bounds} and Table~\ref{tab:nobeta_10yr_cut_bounds}). It is evident that, as the lightest neutrino mass increases, the degeneracy in the ($M_\mathrm{MW}$, $n_0$) plane also worsens: while for $M_\mathrm{MW}$, given the difficulty to determine it, the effect is less strong (notice also the scale effect, given the prior spanning several orders of magnitudes), for $n_0$ we have a significant increase in the uncertainties, as $m_\mathrm{lightest}$ increases. Making the exposure time 10 times bigger allows us to gain one order of magnitude in the determination of $M_\mathrm{MW}$, independently of the lightest neutrino mass, as can be seen from the labels in both Figure~\ref{fig:degeneracy} and~\ref{fig:nobeta_10yr_cut_bounds}.

\section{Conclusions}
\label{sec:conclusions}

The cosmic neutrino background (C$\nu$B) is a fundamental prediction of the standard cosmological model and we have indirect probes of its existence, although it has not been directly detected yet. One of the main challenges associated with its detection is the small energy that these neutrinos carry, which makes the probability of interaction remarkably small. 

The most promising method proposed for its direct detection so far, neutrino capture on $\beta$-unstable nuclei, in particular on Tritium nuclei, is the one adopted by the PTOLEMY experiment. The interaction rate directly depends on the local relic neutrino density, which can be enhanced by an effect known as gravitational clustering. This generates local overdensities with respect to the average neutrino density, whose magnitude depends on both the mass of the Milky Way, $M_\mathrm{MW}$, and the mass of each neutrino, $m_\nu$. Consequently, a detection of the C$\nu$B through neutrino capture could also represent a non-astrophysical probe of the local properties of our Galaxy, in addition to a confirmation of the $\Lambda$CDM model and a test of neutrino properties. 

Focusing on a PTOLEMY-like experiment, in this work we have assessed whether this dependence could be exploited to indirectly constrain $M_\mathrm{MW}$, considering different energy resolutions, $\Delta$, tritium masses, $m_\mathrm{Tr}$, and values of the mass of the lightest neutrino, $m_\mathrm{lightest}$, in two different scenarios: a complete one and a simplified one, where the difference lies in whether the information on the $\beta$ spectrum is sampled or fixed, respectively.

In the complete scenario, the constraints on both $n_0$ and $M_\mathrm{MW}$ improve as we increase the target mass and with a better energy resolution. Nevertheless, for all the cases under consideration, no informative measurement of $M_\mathrm{MW}$ can be obtained, even for a target mass of $m_\mathrm{Tr}=10^4$ g (already a hundred times higher than the PTOLEMY target of 100 g). 

To identify the possible origin of this limitation, we considered a simplified scenario where the information related to the $\beta$ spectrum is assumed to be known, i.e.\ it is fixed in the analysis. This does not significantly improve the constraints with respect to the complete case, indicating that the sensitivity is mainly limited by the small number of capture events. Nevertheless, this removes some degeneracies between parameters and it speeds up the computations, allowing us to explore over-optimistic experimental setups. Our best reconstruction is obtained for a target of $m_\mathrm{Tr}=10^5$ g, an exposure time of $T=10$ years, $\Delta=3$ meV and $m_\mathrm{lightest}=10$ meV, for which we find $M_\mathrm{MW}=(2.02^{+2.39}_{-1.6})\times10^{12}M_\odot$ at 68\% C.L.. Even in this case, only an upper limit can be set at 95\% C.L., $M_\mathrm{MW}<7.47\times10^{12}M_\odot$\footnote{These results correspond to the full prior on $M_\mathrm{MW}\in\mathcal{U}[10^3,10^{15}]M_\odot$, see Table~\ref{tab:summarynobeta}, not on the reduced one.}.

Our study does not include the effects associated with the gravitational deflection of relic neutrinos by the Milky Way, which could lead to anisotropies in the local neutrino distribution. Although these effects could provide additional information on our local environment and help place constraints on $M_\mathrm{MW}$, a directional analysis would be needed. Given that this is not foreseen in a standard PTOLEMY-like experiment, we decided not to include it here.

In conclusion, our results show that neutrino capture is not expected to have a precision comparable to that of astrophysical determinations of the Milky Way mass. Nevertheless, it could provide, in principle, an independent measurement based on a different physical observable, in analogy with the use of neutrinos to study the interior of the Earth, see e.g.~\cite{Gonzalez-Garcia:2007wfs,Donini:2018tsg,Hajjar:2023knk}. Although a $M_{MW}$ measurement is still far from the technological specifications of the PTOLEMY experiment currently under development, it will be worth investigating whether a direction-sensitive observation may have a better sensitivity and allow us to obtain more competitive constraints. This might turn out to be a more effective technological improvement than simply scaling to higher amounts of tritium, but such studies are left for future work.

\acknowledgments

We thank Nicola Barbieri for providing the not yet public version of his code \texttt{unchained} to derive the constraints on our model.
P.G.\ is supported by the SO project CEX2023-001292-S funded by MCIU/AEI/10.13039/501100011033 and by the European Union’s Horizon Europe programme under Marie Skłodowska-Curie Actions – Staff Exchanges (SE) grant agreement No 101086085-ASYMMETRY. S.G.\ is supported by the Research grant TAsP (Theoretical Astroparticle Physics) funded by Istituto Nazionale di Fisica Nucleare (INFN), through the Ram\'on y Cajal contract RYC2023-044611-I funded by MICIU/AEI/10.13039/501100011033 and FSE+, and by the Spanish grant PID2023-147306NB-I00 (MCIU/AEI/10.13039/501100011033). P.G.\ would like to thank CERN, the University of Sheffield and the University of Southampton for their hospitality during the realization of this work.

\bibliographystyle{JHEP}
\bibliography{biblio}

\end{document}